\documentclass[nofootinbib,a4paper,11pt]{article}
\usepackage[english]{babel}
\usepackage{jheppub}
\usepackage[T1]{fontenc}
\usepackage[utf8]{inputenc}
\usepackage{float}
\usepackage{slashed}
\usepackage{multicol,multirow}
\usepackage{amssymb}
\usepackage{amsmath}
\usepackage{subcaption}
\usepackage{array}
\usepackage[dvipsnames]{xcolor}
\usepackage{hyperref}
\hypersetup{colorlinks=true}
\usepackage{longtable}
\usepackage{graphics,graphicx,epsfig,ulem,booktabs}
\numberwithin{equation}{section}
\usepackage{url}
\usepackage{physics}
\usepackage{graphicx}
\usepackage{simpler-wick}
\usepackage{feynmp}
\usepackage[compat=1.1.0]{tikz-feynman} 
\tikzfeynmanset{warn luatex=false}
\usepackage{bm}
\usepackage[fleqn]{nccmath}
\usepackage{bbold}
\usepackage{kantlipsum}
\usepackage{braket}
\usepackage{empheq}
\usepackage[most]{tcolorbox}
\usepackage[compatibility=false]{caption}
\usepackage{subcaption}
\usepackage{fancyhdr} 
\usepackage{longtable}
\usepackage{pgfplots}
\usepackage[nameinlink,capitalize]{cleveref}
\usepackage{orcidlink}
\usepackage{siunitx}

\newcommand{\eps}{\epsilon}

\newcommand{\qDl}[1]{(\bar q\overleftarrow{D}_{#1})}

\newcommand{\Mm}{(1-\gamma_5)}
\newcommand{\Pp}{(1+\gamma_5)}
\newcommand{\bsig}{\ensuremath{\beta_{\sigma}}}
\newcommand{\bsige}{\ensuremath{\beta_{\sigma^{(8)}}}}
\newcommand{\JPI}{J_{\mathrm{PI}}}
\newcommand{\JWA}{J_{\mathrm{WA}}}
\newcommand{\JWAt}{J_{\mathrm{WA}_2}}
\newcommand{\KPI}{K_{\mathrm{PI}}}
\newcommand{\KWA}{K_{\mathrm{WA}}}
\newcommand{\KWAt}{K_{\mathrm{WA}_2}}

\newcolumntype{C}[1]{>{\centering\let\newline\\\arraybackslash\hspace{0pt}}m{#1}}

\makeatletter
\AddToHook{cmd/appendix/before}{\def\cref@section@alias{appendix}}
\makeatother
\pgfplotsset{compat=1.18}

\hypersetup{%
  colorlinks=true, linktocpage=true, pdfstartpage=1, pdfstartview=FitV,
  breaklinks=true, pageanchor=true,
  pdfpagemode=UseNone,
  plainpages=false, bookmarksnumbered, bookmarksopen=true, bookmarksopenlevel=1,
  hypertexnames=true, pdfhighlight=/O,
  urlcolor=RoyalBlue, linkcolor=RoyalBlue, citecolor=RoyalBlue,
  pdftitle={Dimension-Seven Two-Quark Contributions to Inclusive Nonleptonic b-Hadron Decays},
  pdfauthor={Martin Lang, Alexander Lenz, Ali Mohamed},
  pdfsubject={},
  pdfkeywords={},
  pdfcreator={pdfLaTeX},
  pdfproducer={LaTeX with hyperref}
}

\title{\boldmath
Dimension-Seven Two-Quark Contributions to Inclusive Nonleptonic \(b\)-Hadron Decays
}

\preprint{{\small P3H-26-102, SI-HEP-2026-30}}

\author[a]{Martin Lang\orcidlink{0000-0002-8610-1376}}
\author[a]{, Alexander Lenz\orcidlink{0000-0003-3976-035X}}
\author[a]{, Ali Mohamed\orcidlink{0009-0006-3466-2709}}

\affiliation[a]{Physik Department, Universit\"{a}t Siegen, Walter-Flex-Str. 3, D-57068 Siegen, Germany,\\
and Cluster of Excellence ``Color meets Flavor,''
Universit\"at Siegen, 57068 Siegen, Germany}

\emailAdd{martin.lang@uni-siegen.de}
\emailAdd{alexander.lenz@uni-siegen.de}
\emailAdd{ali.mohamed@uni-siegen.de}

\abstract{

We present the complete matching coefficients of 
the tree-level dimension-seven $\mathcal{O}(1/m_b^4)$ 
two-quark contributions to the Heavy Quark Expansion
(HQE) involving current-current transitions for all nonleptonic decays $b \to q_1 \bar{q}_2 q_3$. 
While reproducing the corresponding results for semileptonic decays, our calculation reveals 
that nonleptonic decays probe the distinct colour components of the dimension-7 operators: 
specifically, the colour-singlet parts, which in semileptonic decays 
appear only in a certain combination with their colour-octet counterparts.
We further discuss in detail the scheme dependence of the definition of the four-quark operator matrix elements relevant to describe spectator effects.
Pending future calculations of the four-quark dimension-7 matrix elements, our results represent 
a major step towards a complete $\mathcal{O}(1/m_b^4)$ HQE for total $b$-quark decay widths.
}

\begin{document}

\maketitle
\flushbottom


 \thispagestyle{empty} 

\section{Introduction}
\label{sec:intro}
The lifetimes of $B$ mesons are measured with uncertainties at the few-per-mille
level \cite{HeavyFlavorAveragingGroupHFLAV:2024ctg}, while $b$-baryon lifetimes are slightly less well known.
This experimental precision provides a strong motivation
for improving the corresponding theoretical predictions,
whose uncertainties remain substantially larger.
A systematic description is provided by the heavy quark
expansion (HQE), which expresses inclusive decay widths
in terms of perturbatively calculable short-distance
coefficients and nonperturbative hadronic matrix 
elements, organised in powers of $\Lambda_{\mathrm{QCD}}/m_b$
\cite{Lenz:2014jha,Albrecht:2024oyn,Khoze:1983yp,Shifman:1984wx,Khoze:1986fa,Chay:1990da,Bigi:1991ir,Bigi:1992su,Bigi:1993fe,Blok:1993va,Mannel:1993su,Manohar:1993qn}.
Reducing the theoretical uncertainties therefore
requires progress in both the perturbative expansion
and the power-suppressed contributions.
Nonleptonic decays have a more complicated theoretical 
structure than their semileptonic counterparts,
but they dominate the total $B$-meson decay width.
Thus determining higher-order power corrections to 
nonleptonic decays is an essential step towards exploiting the precision of the lifetime measurements.
\\
Substantial progress has recently been made in the 
perturbative description of inclusive nonleptonic 
decays. 
The determination of the next-to-next-to-leading order
QCD corrections to the free-quark decay rates 
\cite{Egner:2024azu} has reduced their
renormalisation-scale dependence and improved
predictions for total widths, lifetime ratios, and semileptonic branching
fractions of $B$ mesons \cite{Egner:2024lay} 
and $b$-baryons  \cite{Lenz:2026hby}.
These developments strengthen the motivation for 
extending the power expansion and assessing its 
convergence.
Next-to-leading order $\alpha_s$-corrections have been determined to
the Wilson coefficient of the chromo-magnetic operator
for nonleptonic decays in Refs.~\cite{Mannel:2023zei,Mannel:2024uar,Mannel:2025fvj}.
These corrections have settled the sign ambiguity of
the tree-level contribution of the chromo-magnetic operator.
The nonleptonic Darwin contribution at order $1/m_b^3$
\cite{Lenz:2020oce,Mannel:2020fts,Moreno:2020rmk}
provides a further relevant example for the importance of power corrections:  despite its formal
strong power suppression,  a significant numerical impact was found.
At the order $1/m_b^3$ the mixing of four-quark contributions into the two-quark contribution 
arises as a new theoretical feature. 
Concerning the theoretical status of the four-quark
contribution: recently the 
NNLO-QCD corrections to the Wilson coefficients of the four-quark operators with mass dimension six have been determined \cite{Moretti:2026waq}. Matrix elements of these four-quark operators have been determined with lattice QCD using the gradient flow formalism 
\cite{Black:2026dzp,Black:2026qfv} and with 3-loop sum rules in HQET \cite{Kirk:2017juj,Black:2024bus}.
\\
A controlled assessment of the next order in the power
series, i.e. the order $1/m_b^4$,  requires
the corresponding dimension-seven short-distance
coefficients and of the matrix elements of the 
four-quark operators with mass dimension seven.
Preliminary results of the Wilson coefficient of the
two-quark contribution to nonleptonic decays have been
presented in the thesis
\cite{Mohamed:2026yin}. Very recently the same Wilson
coefficients have been determined in Ref.
\cite{Liu:2026qcz}. In the current work we update the
results of Ref. \cite{Mohamed:2026yin}, confirm the 
results of Ref. \cite{Liu:2026qcz} for one 
renormalisation scheme and further extend the results
to different schemes. 
It is interesting to note that currently no 
determination of the mass dimension seven four-quark
matrix elements exists beyond factorisation
approximation, while the NLO-QCD corrections to the
Wilson coefficient of these operators have been
calculated in Ref.  \cite{Liu:2026icp}.
Power corrections at order $1/m_b^4$ have already been
studied extensively for inclusive semileptonic decays
\cite{Dassinger:2006md,Mannel:2010wj,Mannel:2023yqf}.
For total widths, reparametrisation invariance allows 
these corrections to be organised in terms of a reduced
set of hadronic parameters
\cite{Mannel:2018mqv,Fael:2018vsp}.
\\
More specifically, in this work we calculate the 
dimension-seven two-quark contributions to inclusive nonleptonic $B$-meson decay widths at leading order in QCD. We consider the Standard Model (SM)
current--current transitions $b\to c\bar u d$,
$b\to c\bar c s$, $b\to u\bar c s$, and $b\to u\bar u d$,
together with their CKM-related channels, 
retaining the full charm-quark mass dependence.
Although we formulate the calculation explicitly for
$B$ mesons, the short-distance matching coefficients
are independent of the external hadronic state and
therefore apply equally to other $b$ hadrons, including
$b$-baryons. The dependence on the hadron enters then through
the corresponding matrix elements of the local HQE
operators.
Preliminary results for the dimension-seven two-quark
contributions were presented in Ref.~\cite{Mohamed:2026yin},
using a four-dimensional calculation with finite light-quark
masses as infrared regulators. These results have subsequently
been revised and extended in the present work.
We perform the calculation using the background-field
method in Fock--Schwinger gauge.
The resulting two-quark contributions exhibit infrared
(IR) divergences, which we regularise using two independent
approaches: i) finite light-quark masses in four dimensions
and ii) dimensional regularisation with massless light quarks.
The IR divergences are removed by matching to the
renormalised two-quark projections of dimension-seven
four-quark operators, together with the subleading
projections of dimension-six four-quark operators.
This procedure yields IR-finite short-distance coefficients.
A distinctive feature of nonleptonic decays is their
sensitivity to the colour structure of dimension-seven
two-quark operators, because gluons can couple to each of the three internal quark lines and the weak operators admit different colour contractions.
While semileptonic widths depend only on fixed
combinations of colour-singlet and colour-octet
gluonic contributions, nonleptonic widths also probe
the colour-singlet components separately.
Consequently, the number of independent dimension-seven
two-quark matrix elements increases from five in
semileptonic decays to seven in nonleptonic decays.
These additional hadronic parameters cannot be
determined from semileptonic observables alone.
\\
Our results supply the two-quark matching coefficients
needed for a systematic treatment of inclusive nonleptonic
widths through order $1/m_b^4$. Their phenomenological
application requires nonperturbative information on the
additional colour components, together with the
dimension-seven spectator matrix elements.
They therefore provide an essential ingredient for
improving predictions of $b$-hadron lifetimes and inclusive
branching fractions, and for assessing the size of
higher-order power corrections within the HQE.
\\
The remainder of this paper is structured as follows.
In \cref{sec:HQE} we very briefly summarise the theoretical status of the heavy quark expansion, while \cref{sec:calculation} outlines our calculation, 
starting with the operator basis and diagrammatic contributions in \cref{sec:operator-basis} and then discussing the explicit calculation in \cref{subsec:explicit-calculation}. 
\cref{sec:infrared} is devoted to the regularisation of the IR divergences.
Our first scheme using finite light-quark masses is described in \cref{subsec:IRmass},
our second scheme using dimensional regularisation is discussed in \cref{subsec:IRdimreg}. Scale and scheme dependence are studied in \cref{subsec:schemedependence}.
Analytic results will be presented in \cref{sec:results} and we conclude in \cref{sec:outlook}.
In the appendix we discuss the expansion of the quark propagator, the trace formulas for colour-decomposed matrix elements and the $\Delta B = 0$ operator basis.

\section{The Heavy Quark Expansion}
\label{sec:HQE}
Inclusive nonleptonic decays of $b$-hadrons are described
by the effective weak $\abs{\Delta B} = 1 $ Hamiltonian
$\mathcal H_{\mathrm{eff}}$. 
The current--current contributions are governed by
\begin{align}
\mathcal H_{\mathrm{eff}}
&=\frac{4G_F}{\sqrt{2}}
\sum_{q_1,q_2=u,c}\sum_{q_3=d,s}
V_{q_1b}V_{q_2q_3}^{*}
\left[
C_1(\mu_1)Q_1^{q_1q_2q_3}
+C_2(\mu_1)Q_2^{q_1q_2q_3}
\right]+\mathrm{h.c.},
\label{eq:Heff}
\end{align}
where $G_F$ is the Fermi constant, $V_{ij}$ denote
the CKM matrix elements, and $C_{1,2}(\mu_1)$ are
the Wilson coefficients evaluated at the
short-distance renormalisation scale $\mu_1$.
The four-quark operators are defined as
\begin{equation}
Q_1^{q_1q_2q_3}
=(\bar q_1^{\,i}\gamma_\mu P_L b^i)
(\bar q_3^{\,j}\gamma^\mu P_L q_2^j) \,,
\qquad
Q_2^{q_1q_2q_3}
=(\bar q_1^{\,i}\gamma_\mu P_L b^j)
(\bar q_3^{\,j}\gamma^\mu P_L q_2^i) \,,
\label{eq:Q12}
\end{equation}
with $P_{L,R}=(1\mp\gamma_5)/2$, and $i,j$ are colour indices.
\\
The inclusive decay width is obtained from the optical theorem,\footnote{
For definiteness, we formulate the calculation for $B$ mesons,
using $M_B$ and $p_B$ for their mass and momentum.
The resulting short-distance matching coefficients are universal and apply equally to other $b$ hadrons;
only the hadronic matrix elements depend on the particular external state.
}
\begin{equation}
\Gamma(B)=\frac{1}{2M_B}\,
\mathrm{Im}\,\langle B(p_B)|
i\int d^4x\,T\{
\mathcal H_{\mathrm{eff}}(x)
\mathcal H_{\mathrm{eff}}(0)\}
|B(p_B)\rangle,
\label{eq:GammaB}
\end{equation}
where $p_B^\mu=M_Bv^\mu$ and $v^2=1$.
For $m_b\gg\Lambda_{\mathrm{QCD}}$, the time-ordered
product can be expanded in local operators,
resulting in a systematic expansion of the decay width
in inverse powers of the heavy-quark mass.
The resulting heavy-quark expansion (HQE) reads
\begin{align}
\Gamma(B)={}&
\Gamma_3
+\Gamma_5\frac{\langle O_5\rangle}{m_b^2}
+\Gamma_6\frac{\langle O_6\rangle}{m_b^3}
+\Gamma_7\frac{\langle O_7\rangle}{m_b^4}
+\ldots
+16\pi^2\left(
\widetilde\Gamma_6
\frac{\langle\widetilde O_6\rangle}{m_b^3}
+\widetilde\Gamma_7
\frac{\langle\widetilde O_7\rangle}{m_b^4}
+\ldots
\right),
\label{eq:hqe_expansion}
\end{align}
where $\Gamma_d$ and $\widetilde\Gamma_d$ denote
short-distance coefficients multiplying local
two- and four-quark operators of mass dimension $d$, respectively.
Their hadronic matrix elements are normalised as
$\langle O_d\rangle=\langle B|O_d|B\rangle/(2M_B)$.
A sum over independent operators at each dimension
is understood. The short-distance coefficients
admit a perturbative expansion in the strong coupling,
\begin{equation}
\Gamma_d
=\Gamma_d^{(0)}
+\frac{\alpha_s}{4\pi}\Gamma_d^{(1)}
+\left(\frac{\alpha_s}{4\pi}\right)^2
\Gamma_d^{(2)}+\ldots\,,
\label{eq:perturbative_expansion}
\end{equation}
and analogously for $\widetilde\Gamma_d$.
\\
The leading contribution, $\Gamma_3$, corresponds to
the free $b$-quark decay and is known through
next-to-next-to-leading order (NNLO) in QCD for
nonleptonic current--current transitions
\cite{Egner:2024azu}.
The first power corrections arise at order
$1/m_b^2$ from the kinetic and chromomagnetic
operators. Their nonleptonic coefficients have
been determined at next-to-leading order (NLO)
in QCD
\cite{Mannel:2023zei,Mannel:2024uar,Mannel:2025fvj}.
At order $1/m_b^3$, the two-quark contributions
involve the Darwin and spin--orbit operators.
The corresponding nonleptonic coefficients are
known at leading order (LO) in QCD
\cite{Lenz:2020oce,Mannel:2020fts,Moreno:2020rmk},
including recent results for the contributions
of QCD-penguin operators \cite{Lang:2025ios}.
For inclusive semileptonic decays higher-dimensional
two-quark corrections have been investigated up 
to  order $1/m_b^5$
\cite{Dassinger:2006md,Mannel:2010wj,
Mannel:2023yqf,Finauri:2025moments}, while for 
nonleptonic decays  $1/m_b^4$ corrections to two-quark
contributions have been studied in the thesis
\cite{Mohamed:2026yin} and very recently  in Ref.
\cite{Liu:2026qcz}.
\\
Starting at order $1/m_b^3$, four-quark operators
contribute through spectator effects, which are
phase-space enhanced by a factor of $16\pi^2$.
Their short-distance coefficients were determined
at NLO in QCD
\cite{Beneke:2002rj,Franco:2002fc}, and have
recently been extended to NNLO for the dimension-six
contributions to selected heavy-meson lifetime
differences \cite{Moretti:2026waq}.
The dimension-seven spectator contributions, entering
at order $1/m_b^4$, were first calculated at LO in QCD
\cite{Gabbiani:2003pq,Gabbiani:2004tp}.
Recently, NLO QCD corrections to the connected
current--current contributions have been determined,
with results also applicable to bottom decays
\cite{Liu:2026icp,Liu:2026qcz}.
\\
The predictive precision of the HQE also depends
on the nonperturbative matrix elements of the
corresponding local operators. The dimension-five
and dimension-six two-quark matrix elements,
parametrised by $\mu_\pi^2$, $\mu_G^2$, $\rho_D^3$,
and $\rho_{LS}^3$, are constrained by global fits
to moments of inclusive semileptonic $B$-meson
decays \cite{Finauri:2023kte}.
At higher orders, the increasing number of
independent operators makes their determination
considerably more challenging. Estimates of the
dimension-seven and dimension-eight two-quark
matrix elements have been obtained using the
lowest-lying state saturation approximation (LLSA)
\cite{Mannel:2010wj,Heinonen:2014hqe}.
These estimates have also been incorporated into
global fits including power corrections through
order $1/m_b^5$ \cite{Gambino:2016hqe}.
More recently, Fael et al.\ have performed a
unified HQE analysis of inclusive semileptonic
moments, partial branching fractions, and
$B$-meson lifetimes, investigating higher-order
power corrections through $1/m_b^5$
\cite{Fael:2026xaz}.
Nevertheless, the extraction of higher-dimensional
matrix elements remains sensitive to the
assumptions and constraints employed in the fits.
\\
For the dimension-six four-quark operators, the
matrix elements relevant to $B$-meson lifetimes
have been determined using heavy-quark effective
theory (HQET) sum rules
\cite{Kirk:2017juj,King:2021jsq}.
These calculations have recently been extended
to the additional operator structures arising
from general BSM interactions \cite{Black:2024bus}.
Significant progress has also been achieved
in lattice QCD, where the combination of
gradient flow and the short flow-time expansion
has enabled determinations of dimension-six
four-quark matrix elements in the charm
sector, with perturbative matching to the
$\overline{\mathrm{MS}}$ scheme through NNLO
\cite{Black:2026qfv,Black:2026dzp}.
By contrast, the dimension-seven spectator
matrix elements relevant to $B$-meson lifetimes
are still commonly estimated within the
vacuum insertion approximation
\cite{Albrecht:2024oyn}.
\\
In this work, we determine the dimension-seven two-quark
contributions, $\Gamma_7$, to inclusive nonleptonic
$b$-hadron decays at LO in QCD. We consider the
current--current transitions $b\to c\bar ud$,
$b\to c\bar cs$, $b\to u\bar cs$, and
$b\to u\bar ud$, including their CKM-related channels
and we compare our results to Refs.~\cite{Mohamed:2026yin,Liu:2026qcz}.
\section{Outline of the Calculation}
\label{sec:calculation}
\subsection{Operator Basis and Diagrammatic Contributions}
\label{sec:operator-basis}
The two-quark contributions to the HQE are expressed in terms
of local heavy-quark operators. We organise the total width
using the reparametrisation-invariant (RPI) basis~\cite{Mannel:2018mqv,Fael:2018vsp}.
The lower-dimensional hadronic parameters are defined as: 
\begin{align}
2M_B\mu_3
&=\langle B(p_B)|\bar b_v b_v|B(p_B)\rangle,
\nonumber\\
2M_B\mu_G^2
&=\langle B(p_B)|\bar b_v(iD_\alpha)(iD_\beta)
(-i\sigma^{\alpha\beta})b_v|B(p_B)\rangle,
\nonumber\\
2M_B\widetilde\rho_D^3
&=\frac12\left\langle B(p_B)\left|
\bar b_v\left[iD_\mu,
\left[iv\!\cdot D+\frac{(iD)^2}{2m_b},iD^\mu\right]
\right]b_v
\right|B(p_B)\right\rangle.
\label{eq:lower_dim_matrix_elements}
\end{align}
Here $b_v$ denotes the rephased heavy-quark field,
$b(x)=e^{-im_bv\cdot x}b_v(x)$, with
$v^\mu=p_B^\mu/M_B$.
The covariant derivative is defined as
$D_\mu=\partial_\mu-ig_sA_\mu$, and
$\sigma^{\mu\nu}=\frac{i}{2}[\gamma^\mu,\gamma^\nu]$.
In the RPI basis, $\mu_3$ parametrises the leading
heavy-quark bilinear, while $\mu_G^2$ describes
the chromomagnetic interaction of the heavy quark
with the gluon field.
The parameter $\widetilde\rho_D^3$ represents
the RPI completion of the Darwin matrix element,
including higher-order power corrections.\footnote{In this basis, the kinetic $\mu_\pi^2$ and spin--orbit
$\rho_{LS}^3$ contributions do not appear as independent parameters.}
\\
At order $1/m_b^4$, the HQE involves five additional
two-quark matrix elements. Following~\cite{Mannel:2018mqv,Fael:2018vsp}, we define
\begin{align}
    2M_Br_G^4 &= \langle B(p_B)|\bar{b}_v[(iD_\mu),(iD_\nu)][(iD^\mu),(iD^\nu)]b_v|B(p_B)\rangle, \nonumber\\
    2M_Br_E^4 &= \langle B(p_B)|\bar{b}_v[(ivD),(iD_\mu)][(ivD),(iD^\mu)]b_v|B(p_B)\rangle, \nonumber\\
    2M_Bs_B^4 &= \langle B(p_B)|\bar{b}_v[(iD_\mu),(iD_\alpha)][(iD^\mu),(iD_\beta)](-i\sigma^{\alpha\beta})b_v|B(p_B)\rangle, \nonumber\\
    2M_Bs_E^4 &= \langle B(p_B)|\bar{b}_v[(ivD),(iD_\alpha)][(ivD),(iD_\beta)](-i\sigma^{\alpha\beta})b_v|B(p_B)\rangle, \nonumber\\
    2M_Bs_{qB}^4 &= \langle B(p_B)|\bar{b}_v[(iD_\mu),[(iD^\mu),[(iD_\alpha),(iD_\beta)]]](-i\sigma^{\alpha\beta})b_v|B(p_B)\rangle,
    \label{eq:dim7MatrixElements}
\end{align}
Furthermore, the matrix elements $r_G^4$ and $r_E^4$ can be decomposed into colour-singlet and colour-octet components
using the $SU(3)$ colour relation $\{t^a, t^b\} = \frac{1}{N_c}\delta^{ab} + d^{abc} t^c$. Defining
\begin{align}
    2M_B r_G^{(1)} &= \langle B(p_B)|\bar{b}_v b_v\, \big( G_{\mu\nu}^a G^{\mu\nu\,a} \big) |B(p_B)\rangle, \nonumber \\
    2M_B r_G^{(8)} &= \langle B(p_B)|\bar{b}_v t^c b_v\, \big( G_{\mu\nu}^a G^{\mu\nu\,b} \big) d^{abc} |B(p_B)\rangle, \nonumber\\
    2M_B r_E^{(1)} &= \langle B(p_B)|\bar{b}_v b_v\, v_\alpha v_\beta \big( G_{\alpha\nu}^{a} G^{\beta \nu \, a} \big) |B(p_B)\rangle, \nonumber \\
    2M_B r_E^{(8)} &= \langle B(p_B)|\bar{b}_v t^c b_v\, v_\alpha v_\beta \big( G_{\alpha\nu}^{a} G^{\beta \nu \, b} \big) d^{abc} |B(p_B)\rangle.
    \label{eq:color-decomp}
\end{align}
These matrix
elements satisfy
\begin{equation}
r_G^4=-\frac{1}{2N_c}r_G^{(1)}
      -\frac12r_G^{(8)},
\qquad
r_E^4=-\frac{1}{2N_c}r_E^{(1)}
      -\frac12r_E^{(8)}.
\label{eq:dim7_colour_relations}
\end{equation}
Consequently, the dimension-seven two-quark
contributions can be expressed in terms of
the seven hadronic parameters
$r_G^4$, $r_E^4$, $s_B^4$, $s_E^4$, $s_{qB}^4$,
$r_G^{(1)}$, and $r_E^{(1)}$, without introducing
the colour-octet matrix elements as additional
independent quantities.
\\
\begin{figure}[t]
    \centering
    \begin{subfigure}[b]{0.32\textwidth}
        \centering
        \includegraphics[width=\linewidth]{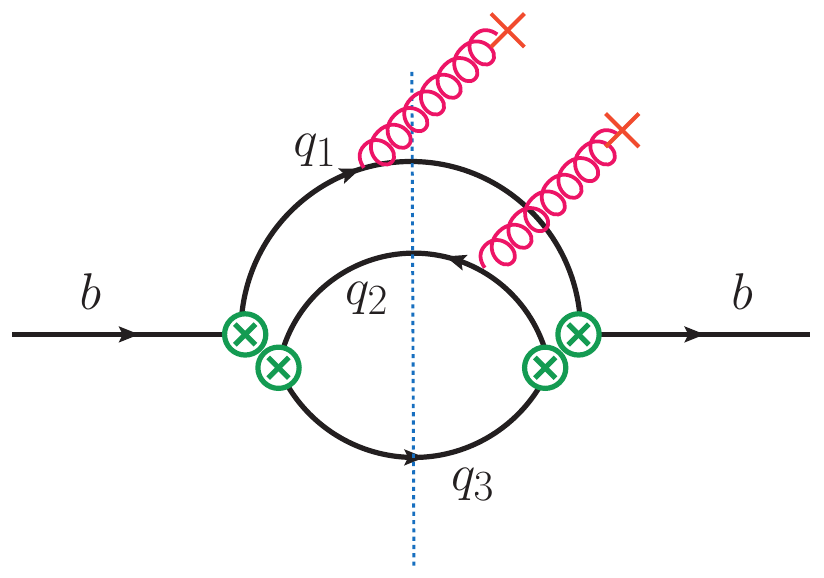}
        \caption{}
        \label{fig:2gluons-crossed}
    \end{subfigure}
    \hfill
    \begin{subfigure}[b]{0.32\textwidth}
        \centering
        \includegraphics[width=\linewidth]{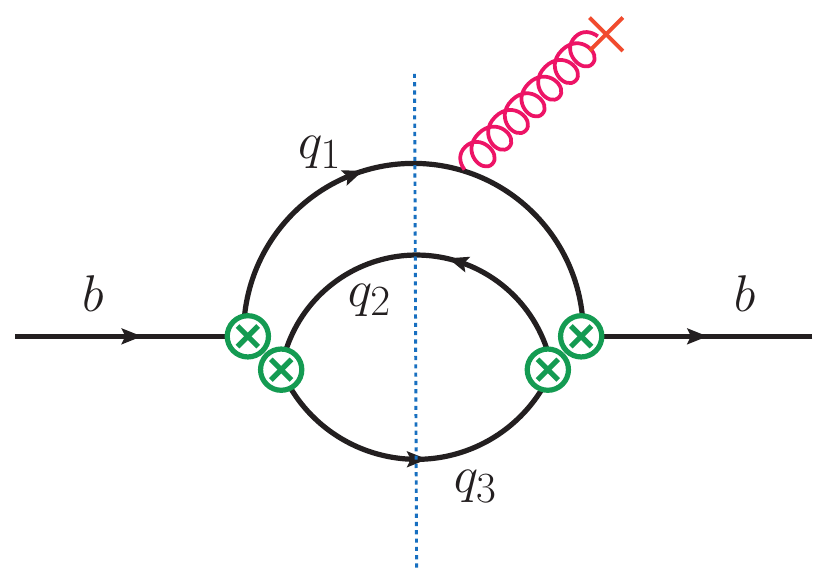}
        \caption{}
        \label{fig:1gluon-deriv}
    \end{subfigure}
    \hfill
    \begin{subfigure}[b]{0.32\textwidth}
        \centering
        \includegraphics[width=\linewidth]{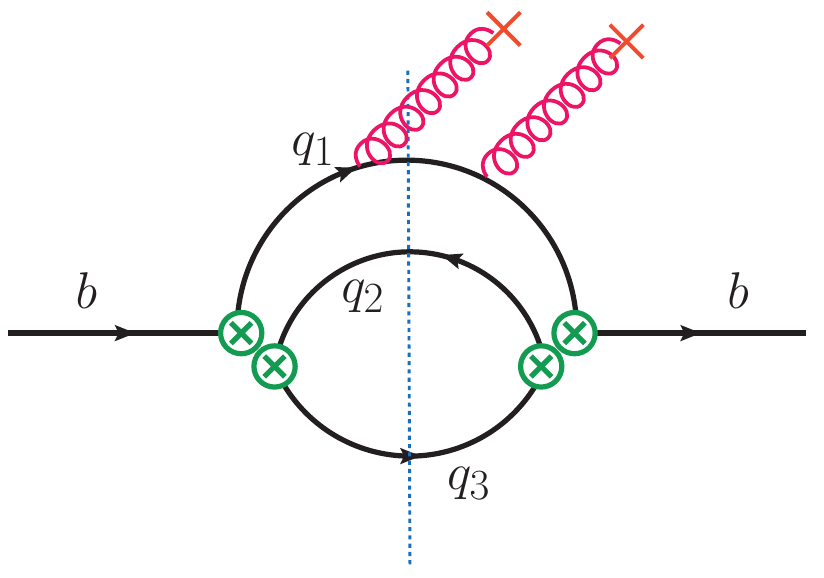}
        \caption{}
        \label{fig:2gluons-same}
    \end{subfigure}
\caption{Representative diagrams for dimension-7 two-quark contributions to 
         $b\to q_1 \bar{q}_2 q_3$ decays:
         (a) two gluons connecting different quark lines,
         (b) a single gluon with two covariant derivatives $D_{\mu}D_{\nu}G_{\rho\sigma}$,
         (c) two gluons attached to the same propagator.
         Shown here are representative topologies; the gluons can be attached to different 
         quark propagators depending on the colour structure (see text). Dashed blue lines indicate 
         the cut for forward matrix elements.}
    \label{fig:dim7-diagrams}
\end{figure}
In semileptonic $b\to c\ell\nu$ decays, the width depends
only on the combinations defined in
\cref{eq:dim7MatrixElements} \cite{Mannel:2023yqf}.
As we shall see, nonleptonic decays also probe the
separate colour-singlet components $r_G^{(1)}$ and
$r_E^{(1)}$, providing additional sensitivity to
the dimension-seven hadronic matrix elements.
\\
To determine the dimension-seven two-quark coefficients,
we employ the background-field method in Fock--Schwinger
(FS) gauge, $x^\mu A_\mu(x)=0$
\cite{Novikov:1984ecy,Lenz:2020oce}.
In this gauge, the gluon field can be expanded in terms
of the field-strength tensor and its covariant derivatives
at the origin, allowing a systematic expansion of the
internal quark propagators.
The relevant contributions at this order involve either
two gluon field-strength tensors, $G_{\mu\nu}G_{\rho\sigma}$,
or a single field strength with two additional covariant
derivatives, $D_\mu D_\nu G_{\rho\sigma}$, where
\begin{equation}
G_{\mu\nu}=-i[iD_\mu,iD_\nu],
\qquad
D_\mu D_\nu G_{\rho\sigma}
=i[iD_\mu,[iD_\nu,[iD_\rho,iD_\sigma]]].
\label{eq:gluon_commutators}
\end{equation}
These structures arise from three distinct classes
of diagrams, illustrated in \cref{fig:dim7-diagrams}:

\begin{enumerate}
    \item \textbf{Crossed gluon insertions:}
    Two soft gluons attached to different quark propagators,
    each generating one field-strength tensor $G_{\mu\nu}$
    through the linear background-field expansion
    (\cref{fig:2gluons-crossed}).

    \item \textbf{Single gluon with derivatives:}
    A single gluon attached to one quark propagator,
    expanded to include two additional covariant derivatives
    of the field strength, $D_\mu D_\nu G_{\rho\sigma}$
    (\cref{fig:1gluon-deriv}).

    \item \textbf{Double gluon emission:}
    Two gluons attached to the same quark propagator,
    corresponding to the quadratic background-field
    expansion and generating $G_{\mu\nu}G_{\rho\sigma}$
    (\cref{fig:2gluons-same}).
\end{enumerate}
The higher-order background-field propagator expansions
required for cases (2) and (3) are derived in
\cref{app:qpropagator}.
\\With the technical foundation in place, we turn to the operator content. 
The decay rate in \cref{eq:GammaB}, originating from the effective Hamiltonian 
\cref{eq:Heff}, receives contributions from three operator products: 
$Q_1 \otimes Q_1$, $Q_2 \otimes Q_2$, and $Q_1 \otimes Q_2$. 
The colour structure of each product determines which quark lines can emit 
soft gluons; the allowed emission patterns are summarised in 
\cref{tab:gluon-attachments}. Nevertheless, explicit calculation shows that not all colour-allowed diagrams contribute: many vanish after evaluation of the Dirac and Lorentz structure, leading to significant simplifications as detailed in the following section. 

\begin{table}[t]
\centering
\begin{tabular}{lccc}
\toprule
Operator product & Crossed gluon exchange & Single gluon ($D^2G$) & Double gluon ($G^2$) \\
\midrule
$Q_1 \otimes Q_1$ & $q_2$--$q_3$ & $q_1$ & $q_1$, $q_2$, $q_3$ \\
$Q_2 \otimes Q_2$ & $q_1$--$q_2$ & $q_3$ & $q_1$, $q_2$, $q_3$ \\
$Q_1 \otimes Q_2$ & 
$q_1$--$q_2$, $q_1$--$q_3$, $q_2$--$q_3$
 & $q_1$, $q_2$, $q_3$ & $q_1$, $q_2$, $q_3$ \\
\bottomrule
\end{tabular}
\caption{Mapping between operator products and gluon attachments
corresponding to the diagrams in \cref{fig:dim7-diagrams}.
For each product $Q_i \otimes Q_j$, the table lists which
quark lines participate in crossed exchange, single $D^2G$,
and double $G^2$ emissions allowed by the colour structure.}
\label{tab:gluon-attachments}
\end{table}

\subsection{Explicit Calculations}
\label{subsec:explicit-calculation}
The calculation of the tree-level two-quark dimension-seven operator coefficients follows a pattern similar to that of the corresponding dimension-six Darwin operator~\cite{Lenz:2020oce,Mohamed:2025zgx,Lang:2025ios,Mannel:2020fts}. Although ultraviolet (UV) finite at LO, some contributions
exhibit infrared (IR) divergences, which are removed through
matching with the corresponding four-quark operators. 
We employ two complementary regularisation schemes:
a four-dimensional scheme ($D=4$), where IR divergences are regulated by assigning a finite mass to the light quarks, and
dimensional regularisation (DR), where both UV and IR divergences are treated within $D = 4 - 2\epsilon$ dimensions with massless light quarks.
The differences between the resulting matching coefficients
can be attributed to a finite renormalisation of the
$\Delta B=0$ four-quark operators, providing a nontrivial
consistency check of our calculation. 
We will present both approaches and discuss the associated scheme dependence in \cref{sec:infrared}.
\\
Furthermore, we perform the two calculations using independent computer programs.
For the first calculation with light-quark masses as a regulator we employ \texttt{FeynCalc}~\cite{Mertig:1990an,Shtabovenko:2016sxi} and perform the integration-by-parts (IBP) reduction in \texttt{LiteRed}~\cite{Lee:2012cn}.
In the second approach (dimensional regularisation), we use \texttt{qgraf} \cite{Nogueira:1991ex} to generate the Feynman diagrams, map them to symbolic expressions and integral families with \texttt{tapir} \cite{Gerlach:2022qnc}, reduce the integrals to master integrals with \texttt{Kira} \cite{Klappert:2020nbg,Maierhofer:2017gsa} and use \texttt{FORM} \cite{Vermaseren:2000nd,Ruijl:2017dtg,Davies:2026cci} for the remaining steps of the calculation.
The $D$-dimensional master integrals are given by hypergeometric ${}_{2}{F}_1$ functions of $\epsilon$ and $\rho = m_c^2/m_b^2$ \cite{Mannel:2020fts} and are expanded using \texttt{HypExp} \cite{Huber:2005yg,Huber:2007dx} in this approach.
\\
Taking into account the colour structure discussed in
the previous section, we restrict the calculation to
diagrams with non-vanishing colour factors.
Starting from the SM effective Hamiltonian in \cref{eq:Heff} and inserting it into the decay width expression \cref{eq:GammaB}, we systematically account for the three distinct diagrammatic origins of the dimension-seven operators described in \cref{sec:operator-basis}.
The required quark propagators expanded in the background gluon field differ for each topology. For the crossed gluon exchange contributions (\cref{fig:2gluons-crossed}), we use the linear terms in the gluon field from the quark propagator expansion as derived in Ref.~\cite{Lenz:2020oce}.
For the single gluon emission diagrams (yielding $D^2G$ operators, see \cref{fig:1gluon-deriv}), we employ the propagator structures given in \cref{eq:S1-prop-dim7,eq:S1Tilde-prop-dim7}.
Finally, for the double gluon emission diagrams (yielding $G^2$ operators, see \cref{fig:2gluons-same}), we use the propagator expressions provided in \cref{eq:S2-prop-dim7,eq:S20x-prop-dim7}.
This systematic approach enables the independent evaluation of each contribution.\footnote{To ensure that no contributions are overlooked, the
$D$-dimensional calculation follows an independent procedure.
We insert the full propagator expansion for all internal quarks, truncate at the appropriate order in $1/m_b$ and rely on colour and Dirac algebra to eliminate all vanishing terms.}
\\The resulting master integrals are the same as those arising in the dimension-six Darwin term calculations. After evaluating the integrals and taking the imaginary part, one obtains the generic structure
\begin{equation}
\begin{aligned}
 \mathcal{G}(p_b) \ 
 \langle B(p_B)\,|\,\bar b_v(0) \, 
 \mathcal{M}^{\mu_1 \dots \mu_4} \,
 (iD_{\mu_1}) \dots (iD_{\mu_4}) \,
 b_v(0) \,|\, B(p_B) \rangle \,,
\end{aligned}
\label{eq:MEGeneral}
\end{equation}
where $\mathcal{G}(p_b)$ contains the kinematic dependence on the internal quark masses and the external momentum $p_b$, while $\mathcal{M}^{\mu_1 \dots \mu_4}$ denotes the Dirac matrix structure carrying the Lorentz indices. Up to four covariant derivatives are retained at \(\mathcal{O}(1/m_b^4)\). 
Moreover, using the decomposition of the \(b\)-quark momentum $p_b^\mu = m_b v^\mu + i D^\mu \,,$
one can expand the lower-dimensional operators to extract contributions at \(\mathcal{O}(1/m_b^4)\), for more details see e.g. Ref.~\cite{Lenz:2020oce}. 
Finally, the resulting matrix elements are expressed in terms of the dimension-seven HQE basis defined in \cref{eq:dim7MatrixElements,eq:color-decomp}, using the trace formulas of Ref.~\cite{Mannel:2023yqf} together with those derived in \cref{app:trace-formulas}.
\\The explicit calculation yields the following pattern of surviving contributions. 
Our evaluation shows that for $Q_1 \otimes Q_1$ and $Q_2 \otimes Q_2$, all crossed gluon exchange diagrams and single $D^2G$ emissions vanish identically.
For the mixed product $Q_1 \otimes Q_2$, only specific configurations survive: among the possible crossed exchanges, only $q_1$--$q_3$ contributes, and among the single $D^2G$ emissions, only attachment to $q_2$ yields a non-zero result.
In all cases, double $G^2$ emissions contribute from all quark lines. 
These cancellations mirror similar patterns observed at dimension-5 ($1/m_b^2$), where colour-allowed structures vanish after explicit calculation due to combined effects of Dirac algebra and the antisymmetry of the gluon field-strength tensor, see e.g.\ the dimension-5 calculations in coordinate space in Ref.~\cite{Piscopo:2021ogu}.
\\
Moreover, we find that although the FS gauge breaks translational invariance (see \cref{app:qpropagator}), resulting in 
$S(x,0) \neq S(0,x)$, the contributions from $S(x,0)$ and $S(0,x)$ to the decay rate combine to give an overall factor of 2. This factor is the same as observed in all tree-level calculations at lower dimensions in the HQE.

\section{Regularisation of infrared divergences}\label{sec:infrared}
\subsection{Light-quark mass as a regulator in four dimensions}\label{subsec:IRmass}
\begin{figure}[t]
    \centering
    \raisebox{-0.09cm}{
    \begin{subfigure}[b]{0.3\textwidth}
        \centering
        \includegraphics[width=\linewidth]{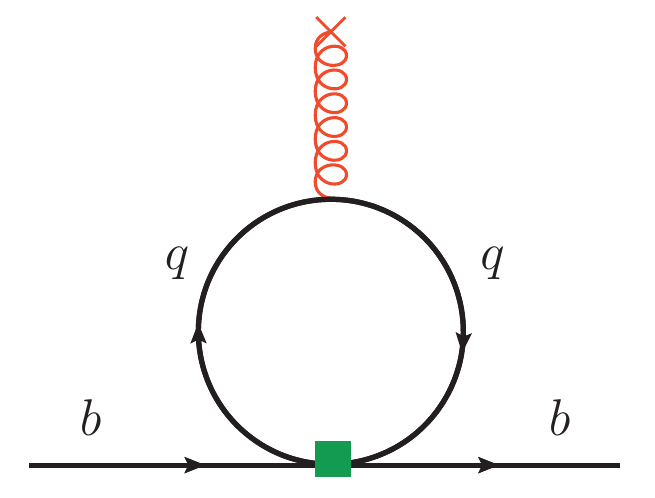}
        \caption{}
        \label{fig:mixonegluon}
    \end{subfigure}
    }
    \begin{subfigure}[b]{0.3\textwidth}
        \centering
        \includegraphics[width=\linewidth]{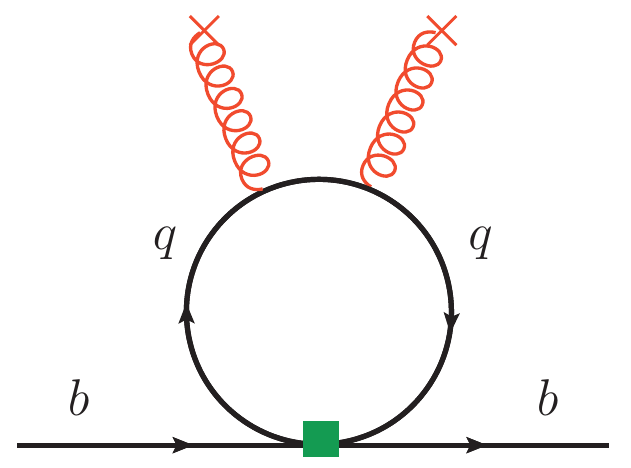}
        \caption{}
        \label{fig:mixtwogluon}
    \end{subfigure}
\caption{Diagrams for the mixing between two-quark and four-quark dimension-seven operators in the HQE.
         (a) Single gluon emission from a light quark propagator, corresponding to the $D^2G$ term.
         (b) Double gluon emission from a light quark propagator, corresponding to the $G^2$ term.
        }
    \label{fig:dim7-MixingDiagrams}
\end{figure}

Regarding the infrared (IR) divergences, we find that the crossed gluon exchange contributions to $Q_1\otimes Q_2$ are finite. 
For the other surviving diagrams, the IR divergences appear as logarithms of the light-quark mass, $\log m_q$, where $q \in \{u,d,s\}$ corresponds to the light quark line to which the gluon emission is attached. 
These IR divergences are canceled by mixing with the corresponding
four-quark contributions. 
In particular, the soft-gluon corrections to the four-quark operators are needed. At this order, there are two types of contributions: a single emission using the propagator with $D^2G$ terms in \cref{eq:S1-prop-dim7}, and a double emission using the propagator with $G^2$ terms in \cref{eq:S2-prop-dim7}. 
The corresponding diagrams are shown in \cref{fig:dim7-MixingDiagrams}.
\\For the four-quark contributions at dimension seven, we adopt the operator basis and results from Ref.~\cite{Gabbiani:2004tp}. The relevant operators  and their colour-rearranged counterparts can be expressed as:
\begin{align}
\nonumber R_0^q &= \frac{1}{m_b^2}\,\bar b_i\gamma^{\mu}\gamma_5\vec{D}^{\alpha}b_i\,
        \bar q_j\gamma_{\mu}(1-\gamma_5)\vec{D}_{\alpha}q_j, &
R_1^q &= \frac{1}{m_b^2}\,\bar b_i\gamma^{\mu}(1-\gamma_5)\vec{D}^{\alpha}b_i\,
        \bar q_j\gamma_{\mu}(1-\gamma_5)\vec{D}_{\alpha}q_j, \\[4pt]
R_2^q &= \frac{1}{m_b^2}\,\bar b_i\gamma^{\mu}(1-\gamma_5)\vec{D}^{\nu}b_i\,
        \bar q_j\gamma_{\nu}(1-\gamma_5)\vec{D}_{\mu}q_j, &
R_3^q &= \frac{m_q}{m_b}\,\bar b_i(1-\gamma_5)b_i\,
        \bar q_j(1-\gamma_5)q_j,
\label{eq:R-operators}
\end{align}
where $q \in \{u,d,s\}$. The colour-rearranged operators, denoted by $\widetilde{R}_i^q$, are obtained from the $R_i^q$ operators by interchanging the colour indices of the $b$ and $q$ spinors.
At one-loop order, the gluon corrections to the four-quark operator matrix elements in \cref{fig:dim7-MixingDiagrams} contain UV and IR divergences. 
We treat UV divergences within DR and perform $\overline{\text{MS}}$ subtraction of the $1/\epsilon$ poles. 
To handle IR divergences, we adopt the same regulator as in the two-quark coefficient 
calculation, keeping the light-quark mass finite in loop integrals. This ensures a consistent cancellation of IR singularities between the two-quark and four-quark sectors.
\\
To avoid closed Dirac traces involving $\gamma_5$,
we first perform Fierz transformations of the operators
in \cref{eq:R-operators} in four dimensions.
Using the rephased heavy-quark field
$b(x)=e^{-im_bv\cdot x}b_v(x)$ and retaining the
leading term $\vec D^\alpha b\to-im_bv^\alpha b_v$,
the resulting open-chain structures read
\begin{align}
R_0^q &=
\frac{2iv^\alpha}{m_b}
(\bar b_{v,i}\gamma_\mu P_L D_\alpha q_j)
(\bar q_j\gamma^\mu P_L b_{v,i})
+\frac{4iv^\alpha}{m_b}
(\bar b_{v,i}P_L D_\alpha q_j)
(\bar q_j P_R b_{v,i}),
\nonumber\\[3pt]
R_1^q &=
-\frac{4iv^\alpha}{m_b}
(\bar b_{v,i}\gamma_\mu P_L D_\alpha q_j)
(\bar q_j\gamma^\mu P_L b_{v,i}),
\nonumber\\[3pt]
R_2^q &=
\frac{2i}{m_b}
(\bar b_{v,i}\gamma^\mu\gamma^\rho\slashed v
P_L D_\mu q_j)
(\bar q_j\gamma_\rho P_L b_{v,i}),
\nonumber\\[3pt]
R_3^q &=
-\frac{2m_q}{m_b}
(\bar b_{v,i}P_L q_j)
(\bar q_jP_L b_{v,i})
-\frac{m_q}{2m_b}
(\bar b_{v,i}\sigma^{\mu\nu}P_L q_j)
(\bar q_j\sigma_{\mu\nu}P_L b_{v,i}).
\label{eq:R-operators-Fierz}
\end{align}
Here terms involving residual covariant derivatives
acting on $b_v$, which contribute at higher orders
in the heavy-quark expansion, have been omitted.
The corresponding expressions for $\widetilde R_i^q$
are obtained by replacing the colour contraction
$(\bar b_{v,i}\ldots q_j)(\bar q_j\ldots b_{v,i})$
with $(\bar b_{v,i}\ldots q_i)(\bar q_j\ldots b_{v,j})$.
\\
The Fierz-rearranged expressions contain only open
fermion chains, allowing the Dirac algebra to be
performed with an anticommuting $\gamma_5$ in
naive dimensional regularisation (NDR).
Since the Fierz identities hold strictly in four
dimensions, we adopt the open-chain structures in
\cref{eq:R-operators-Fierz} as the defining
$D$-dimensional operator basis. The finite parts
of the renormalised mixing contributions are
understood in this scheme.
\\
The resulting expressions for the renormalised matrix elements
in the $\overline{\mathrm{MS}}$ scheme at the scale $\mu_0$ read
\begin{align}
\langle R_0^q(\mu_0)\rangle^{\mathrm{ren}}
&=\frac{1}{192\pi^2m_b}
\left(4r_E^{(1)}-r_G^{(1)}\right),
\nonumber\\[4pt]
\langle R_1^q(\mu_0)\rangle^{\mathrm{ren}}
&=\frac{1}{96\pi^2m_b}
\left[\log\left(\frac{\mu_0^2}{m_q^2}\right)-1\right]
\left(4r_E^{(1)}-r_G^{(1)}\right),
\nonumber\\[4pt]
\langle R_2^q(\mu_0)\rangle^{\mathrm{ren}}
&=\frac{1}{96\pi^2m_b}
\left[\log\left(\frac{\mu_0^2}{m_q^2}\right)-1\right]
\left(4r_E^{(1)}-r_G^{(1)}\right),
\nonumber\\[4pt]
\langle R_3^q(\mu_0)\rangle^{\mathrm{ren}}
&=-\frac{1}{48\pi^2m_b}r_G^{(1)}.
\label{eq:R-renormalized}
\end{align}
For the colour-rearranged operators, we obtain

\begin{align}
\langle\widetilde R_0^q(\mu_0)\rangle^{\mathrm{ren}}
&=\frac{1}{96\pi^2m_b}\Bigg[
r_G^4-4r_E^4
+\left(\log\left(\frac{\mu_0^2}{m_q^2}\right)+\frac12\right)
\left(6s_B^4-s_{qB}^4-4s_E^4\right)
\Bigg],
\nonumber\\[4pt]
\langle\widetilde R_1^q(\mu_0)\rangle^{\mathrm{ren}}
&=\frac{1}{96\pi^2m_b}\Bigg[
\left(\log\left(\frac{\mu_0^2}{m_q^2}\right)-1\right)
\left(2r_G^4-8r_E^4\right)
+\left(\log\left(\frac{\mu_0^2}{m_q^2}\right)+1\right)
\left(s_{qB}^4-6s_B^4+4s_E^4\right)
\Bigg],
\nonumber\\[4pt]
\langle\widetilde R_2^q(\mu_0)\rangle^{\mathrm{ren}}
&=\frac{1}{96\pi^2m_b}\Bigg[
\left(\log\left(\frac{\mu_0^2}{m_q^2}\right)-1\right)
\left(2r_G^4-8r_E^4\right)
\nonumber\\
&\hspace{1.0cm}
+2\left(\log\left(\frac{\mu_0^2}{m_q^2}\right)-9\right)s_B^4
-\left(\log\left(\frac{\mu_0^2}{m_q^2}\right)-3\right)s_{qB}^4
+4\left(\log\left(\frac{\mu_0^2}{m_q^2}\right)+1\right)s_E^4
\Bigg],
\nonumber\\[4pt]
\langle\widetilde R_3^q(\mu_0)\rangle^{\mathrm{ren}}
&=\frac{1}{24\pi^2m_b}r_G^4.
\label{eq:Rtilde-renormalized}
\end{align}

The renormalised matrix elements of $R_i^q$ depend only
on the colour-singlet parameters $r_G^{(1)}$ and
$r_E^{(1)}$ defined in \cref{eq:color-decomp}.
In contrast, the colour-rearranged operators
$\widetilde R_i^q$ involve the dimension-seven
matrix elements defined in \cref{eq:dim7MatrixElements}.
In particular, $r_G^4$ and $r_E^4$ contain both
colour-singlet and colour-octet components, as
shown in \cref{eq:color-decomp}.
\\In addition, when expanding the dimension-six Darwin contribution to $\mathcal{O}(1/m_b^4)$, one must also account for the mixing of dimension-six four-quark operators into dimension-seven ones. 
We use the results and basis for the dimension-six four-quark operators derived in~\cite{Lenz:2022pgw}:
\begin{align}
\mathcal O_1^q &= 4(\bar b\gamma_\mu P_L q)(\bar q\gamma^\mu P_L b), &
\mathcal O_2^q &= 4(\bar b P_L q)(\bar q P_R b),\notag\\
\mathcal O_3^q &= 4(\bar b\gamma_\mu P_L t^a q)(\bar q\gamma^\mu P_L t^a b), &
\mathcal O_4^q &= 4(\bar b P_L t^a q)(\bar q P_R t^a b).
\label{eq:O1-O2-HQET}
\end{align}
After renormalisation in the NDR scheme, their matrix elements up to the dimension-seven basis are expressed as:
\begin{align}
\langle\mathcal O_1^q(\mu_0)\rangle^{\mathrm{ren}}
&=
\frac{1}{6\pi^2}
\left[\log\left(\frac{\mu_0^2}{m_q^2}\right)-1\right]
\widetilde\rho_D^3
+\frac{1}{48\pi^2m_b}
\left[\log\left(\frac{\mu_0^2}{m_q^2}\right)-1\right]
\left(4r_G^4+4s_B^4-s_{qB}^4\right),
\nonumber\\[4pt]
\langle\mathcal O_2^q(\mu_0)\rangle^{\mathrm{ren}}
&=
-\frac{1}{12\pi^2}
\log\left(\frac{\mu_0^2}{m_q^2}\right)
\widetilde\rho_D^3
-\frac{1}{96\pi^2m_b}
\log\left(\frac{\mu_0^2}{m_q^2}\right)
\left(4r_G^4+4s_B^4-s_{qB}^4\right).
\label{eq:dim6-fourquark-projection}
\end{align}
For the colour-octet operators $\mathcal O_3^q$ and
$\mathcal O_4^q$, the corresponding projections are
$-1/(2N_c)$ times those of $\mathcal O_1^q$ and
$\mathcal O_2^q$, respectively.

\subsection{Dimensional regularisation}\label{subsec:IRdimreg}
In a second approach we set the light-quark mass to zero and instead regularise the results as $1/\epsilon$ poles in the dimensional regulator $\epsilon = (4-D)/2$.
Throughout the calculation, Dirac algebra, the trace formalism of \cref{eq:MEGeneral} as well as the matching to $\Delta B = 0$ four-quark operators and the insertion of the $\Delta B = 0$ Wilson coefficients are performed in $D$ dimensions, keeping intermediate $\mathcal{O}(\epsilon)$ terms wherever they combine with $1/\epsilon$ poles.
In order to avoid the problem of $\gamma_5$ matrices in Dirac traces, our calculation of the bare two-quark contribution and of the matching coefficients of the $\Delta B = 0$ operators starts from a version of the effective Hamiltonian in \cref{eq:Heff} where the Hermitian conjugate operators are Fierzed.
The Fierzed form of \cref{eq:Heff} is not exactly identical to \cref{eq:Heff} in $D$ dimensions, but only up to evanescent $\abs{\Delta B} = 1$ operators whose definition becomes relevant at higher order in $\alpha_s$.
With this definition it is possible to work with $\gamma_5$ in naive dimensional regularisation (NDR) and
since we work at leading order in $\alpha_s$ we can work with the Fierzed Hamiltonian as our starting point.
The treatment of the Dirac algebra in the numerator and the trace formalism as well as the $\mathcal{O}(\epsilon)$ pieces of the $\Delta B = 0$ Wilson coefficients of the four-quark operators together with their evanescent operators defines the \textit{scheme} of the calculation.
Since we keep the $\mathcal{O}(\epsilon)$ terms of the $\Delta B = 0$ Wilson coefficients, a recomputation of the coefficients derived in Refs.~\cite{Gabbiani:2003pq,Gabbiani:2004tp} was necessary.
The operator basis used for the matching together with the leading-order matching coefficients is given in \cref{sec:dimregdim7basis}.
Evanescent $\Delta B = 0$ operators contribute finite terms to the renormalised dimension-7 two-quark coefficients.
We have verified that the results are independent of the scheme constants used in their definitions.
The one-loop tadpole diagrams in \cref{fig:dim7-MixingDiagrams} are scaleless in DR with massless light quarks and therefore only contribute a pole; however, the presence of $\mathcal{O}(\epsilon)$ terms in the tadpole numerator and Wilson coefficients leads to the addition of finite terms.
Altogether, we find that the one-loop matrix elements of the $\Delta B = 0$ operators at dimension 6 and 7 give the following contributions to the two-quark HQE parameters.
\begin{align}
  \langle O_1^q\rangle^{\rm ren}&=\frac{-1}{192\pi^2}\Big[\Big(\frac{32}\eps-\frac{208}3\Big)\tilde{\rho}_D^3 +\frac1{m_b}\Big(\Big(\frac{16}\eps-\frac{152}3\Big)(r_G^4+s_B^4)+16(r_E^4+s_E^4)-\Big(\frac4\eps-\frac{38}3\Big)s_{qB}^4\Big)\Big] \,, \notag \\
  \langle O_2^q\rangle^{\rm ren}&=\frac1{192\pi^2}\Big[\Big(\frac{16}\eps-\frac{56}3\Big)\tilde{\rho}_D^3 +\frac1{m_b}\Big(\Big(\frac8\eps-\frac{52}3\Big)(r_G^4+s_B^4)+8(r_E^4+s_E^4)-\Big(\frac2\eps-\frac{13}3\Big)s_{qB}^4\Big)\Big] \,, \notag \\
  \langle P_1^q\rangle^{\rm ren}&=\frac1{192\pi^2m_b}\Big[\Big(\frac4\eps-\frac{22}3\Big)r_G^4
   -\Big(\frac{16}\eps-\frac{88}3\Big)r_E^4 -\Big(\frac{12}\eps+6\Big)s_B^4+\Big(\frac8\eps+\frac43\Big)s_E^4
   +\Big(\frac2\eps-\frac{29}3\Big)s_{qB}^4\Big] \,, \notag \\
  \langle P_2^q\rangle^{\rm ren}&=\frac1{192\pi^2m_b}\Big[-\Big(\frac2\eps-\frac53\Big)r_G^4
   +\Big(\frac8\eps-\frac{20}3\Big)r_E^4 \notag\\
  &\hspace{6.5em}-\Big(\frac6\eps-\frac{63}5\Big)s_B^4+\Big(\frac4\eps-\frac{194}{15}\Big)s_E^4
   +\Big(\frac1\eps-\frac{103}{30}\Big)s_{qB}^4\Big] \,, \notag \\
\langle P_3^q\rangle^{\rm ren}={}&\frac{1}{192\pi^2m_b}\bigg[
     -\frac{1}{N_c}\Big(\frac{2}{\epsilon}-\frac{11}{3}\Big)r_G^4
     +\frac{1}{N_c}\Big(\frac{8}{\epsilon}-\frac{44}{3}\Big)r_E^4
     +\frac{1}{N_c}\Big(\frac{6}{\epsilon}+3\Big)s_B^4
     -\frac{1}{N_c}\Big(\frac{4}{\epsilon}+\frac{2}{3}\Big)s_E^4\nonumber\\
    &\qquad\quad
     -\frac{1}{N_c}\Big(\frac{1}{\epsilon}-\frac{29}{6}\Big)s_{qB}^4
     -\Big(\frac{1}{\epsilon}-\frac{11}{6}\Big)\big(r_G^{(1)}-4r_E^{(1)}\big)\bigg]\,, \notag \\[1ex]
    \langle P_4^q\rangle^{\rm ren}={}&\frac{1}{192\pi^2m_b}\bigg[
     \frac{1}{N_c}\Big(\frac{1}{\epsilon}-\frac{5}{6}\Big)r_G^4
     -\frac{1}{N_c}\Big(\frac{4}{\epsilon}-\frac{10}{3}\Big)r_E^4
     +\frac{1}{N_c}\Big(\frac{3}{\epsilon}-\frac{63}{10}\Big)s_B^4
     -\frac{1}{N_c}\Big(\frac{2}{\epsilon}-\frac{97}{15}\Big)s_E^4\nonumber\\
    &\qquad\quad
     -\frac{1}{N_c}\Big(\frac{1}{2\epsilon}-\frac{103}{60}\Big)s_{qB}^4
     +\frac{1}{2}\Big(\frac{1}{\epsilon}-\frac{5}{6}\Big)\big(r_G^{(1)}-4r_E^{(1)}\big)\bigg],    \notag \\[1ex]
  \langle Q_1^{0,q}\rangle^{\rm ren}&=-\frac1{192\pi^2m_b}\Big[\Big(\frac{16}\eps-\frac{824}{15}\Big)s_B^4+\frac{128}5s_E^4 -\Big(\frac4\eps-\frac{164}{15}\Big)s_{qB}^4\Big] \,, \notag \\
  \langle\bar Q_1^{0,q}\rangle^{\rm ren}&=-\frac1{192\pi^2m_b}\Big[\Big(\frac{16}\eps-\frac{1024}{15}\Big)s_B^4+\frac{128}5s_E^4 -\Big(\frac4\eps-\frac{184}{15}\Big)s_{qB}^4\Big] \label{eq:renophysops} \,.
\end{align}
\begin{align}
  \langle E_1^q\rangle^{\rm ren}&=\frac{8+a_1}{192\pi^2}\Big[32\tilde{\rho}_D^3+\frac1{m_b}\big(16r_G^4+16s_B^4-4s_{qB}^4\big)\Big] \,, \notag \\
  \langle E_2^q\rangle^{\rm ren}&=-\frac{8+a_2}{192\pi^2}\Big[16\tilde{\rho}_D^3+\frac1{m_b}\big(8r_G^4+8s_B^4-2s_{qB}^4\big)\Big] \,, \notag \\
  \langle E^{P,q}_1\rangle^{\rm ren}&=\frac1{192\pi^2m_b}\Big[-4(8+a_1^\prime) r_G^4+16 (8+a_1^\prime) r_E^4 \notag\\
  &\hspace{6.5em}-\Big(\frac{5088}5-12a'_1\Big)s_B^4+\Big(\frac{4928}5-8a'_1\Big)s_E^4-\Big(\frac{1072}5+2a'_1\Big)s_{qB}^4\Big] \,, \notag \\
  \langle E^{P,q}_2\rangle^{\rm ren}&=\frac1{192\pi^2m_b}\Big[2(8 + a_2^\prime) r_G^4-8 (8 + a_2^\prime)r_E^4 \notag\\
  &\hspace{6.5em}-\Big(\frac{1008}5-6a'_2\Big)s_B^4+\Big(\frac{928}5-4a'_2\Big)s_E^4-\Big(\frac{152}5+a'_2\Big)s_{qB}^4\Big] \,, \notag \\
  \langle E^{Q,q}_1\rangle^{\rm ren}&=\langle\bar E^{Q,q}_1\rangle^{\rm ren}=-\langle E^{Q,q}_2\rangle^{\rm ren}
   =-\langle\bar E^{Q,q}_2\rangle^{\rm ren}=\frac1{192\pi^2m_b}\big(32s_B^4-8s_{qB}^4\big) \,, \notag  \\
    \langle E_3^{P,q}\rangle^{\rm ren}={}&\frac{1}{192\pi^2m_b}\bigg[
     \frac{2(8+a_1')}{N_c}\,r_G^4-\frac{8(8+a_1')}{N_c}\,r_E^4
     +\frac{1}{N_c}\Big(\frac{2544}{5}-6a_1'\Big)s_B^4
     -\frac{1}{N_c}\Big(\frac{2464}{5}-4a_1'\Big)s_E^4\nonumber\\
    &\qquad\quad
     +\frac{1}{N_c}\Big(\frac{536}{5}+a_1'\Big)s_{qB}^4
     +(8+a_1')\big(r_G^{(1)}-4r_E^{(1)}\big)\bigg] \,,
    \notag \\[1ex]
    \langle E_4^{P,q}\rangle^{\rm ren}={}&\frac{1}{192\pi^2m_b}\bigg[
     -\frac{8+a_2'}{N_c}\,r_G^4+\frac{4(8+a_2')}{N_c}\,r_E^4
     +\frac{1}{N_c}\Big(\frac{504}{5}-3a_2'\Big)s_B^4
     -\frac{1}{N_c}\Big(\frac{464}{5}-2a_2'\Big)s_E^4\nonumber\\
    &\qquad\quad
     +\frac{1}{N_c}\Big(\frac{76}{5}+\frac{a_2'}{2}\Big)s_{qB}^4
     -\frac{8+a_2'}{2}\big(r_G^{(1)}-4r_E^{(1)}\big)\bigg] \,.
    \label{eq:renoevanops}
  \end{align}
The matrix elements of the octet operators $O_{3,4}^q$, $Q_{2}^{0,q}, \bar{Q}_2^{0,q}$, $E_{3,4}^q$, $E_{3,4}^{q,Q}$ and $\bar{E}_{3,4}^{q,Q}$ are $-1/(2N_c)$ times those of the corresponding colour-singlet operator.

\subsection{Scale and scheme dependence}\label{subsec:schemedependence}
The matching relation at dimension seven can be written
schematically as
\begin{equation}
\left.\mathcal A_{\rm full}\right|_{{\rm dim} \leq 7}
=
\sum_{X;i=6,7} c_X^{(i)}(\mu_0)\langle O_X^{(i)}\rangle
+
\left.
\sum_a c_a^{4q}
\langle \mathcal Q_a^{4q}(\mu_0)\rangle^{\mathrm{ren}}
\right|_{{\rm dim} \leq 7} \,.
\label{eq:dim7-matching}
\end{equation}
Here $\mathcal A_{\rm full}$ denotes the forward-scattering
amplitude calculated in the background gluon field,
$O_X^{(7)}$ denotes the dimension-six and -seven two-quark
operators whose matrix elements are defined in
\cref{eq:dim7MatrixElements,eq:color-decomp},
and $\mathcal Q_a^{4q}$ collectively denotes the
dimension-six and dimension-seven four-quark operators,
including their colour-rearranged counterparts.
In the four-dimensional calculation, we use the
dimension-seven four-quark Wilson coefficients of
Ref.~\cite{Gabbiani:2004tp} and the dimension-six
coefficients of Ref.~\cite{Lenz:2022pgw}, retaining
their contributions through dimension seven, as
discussed in \cref{subsec:IRmass}.
In dimensional regularisation, the corresponding
$\Delta B=0$ matching coefficients are determined
independently in $D=4-2\epsilon$ dimensions, as
discussed in \cref{subsec:IRdimreg} and \cref{sec:dimregdim7basis}.
The matched two-quark coefficients $c_X^{(7)}$
are obtained by subtracting the renormalised
four-quark contributions, including their finite parts.
\\
The subtraction cancels the light-quark mass logarithms (or the infrared $1/\epsilon$ divergence),
leaving a dependence on the renormalisation scale,
\begin{equation}
a_{Xq}\log\left(\frac{m_q^2}{m_b^2}\right)
-
a_{Xq}\log\left(\frac{m_q^2}{\mu_0^2}\right)
=
a_{Xq}\log\left(\frac{\mu_0^2}{m_b^2}\right).
\end{equation}
Here $a_{Xq}$ denotes the coefficient of the IR logarithm
for a given operator structure and light-quark flavour.
The cancellation requires the logarithmic coefficients
obtained from our two-quark calculation to agree with
those determined by the independently calculated
four-quark Wilson coefficients
\cite{Gabbiani:2004tp,Lenz:2022pgw}
and the corresponding mixing matrix elements.
This agreement provides a nontrivial consistency check
of the infrared-singular parts of our calculation,
although it does not independently verify the finite contributions.
\\
The matched coefficients therefore retain dependence
on $\mu_0$, the renormalisation scale of the
$\Delta B=0$ HQE operators.
This scale is distinct from $\mu_1$, at which the
weak-Hamiltonian coefficients $C_{1,2}(\mu_1)$ in \cref{eq:Heff}
are evaluated.
In the complete width, the $\mu_0$ dependence
cancels, to the calculated accuracy, against the
evolution of the hadronic matrix elements governed
by their renormalisation-group equations.
The logarithmic terms in the renormalised four-quark
matrix elements determine their 
scale evolution,
\begin{equation}
\left.
\frac{d}{d\log\mu_0^2}
\langle\mathcal Q_a^{4q}(\mu_0)\rangle^{\mathrm{ren}}
\right|_{\rm dim7}
=
\sum_X K_{aX}\langle O_X^{(7)}\rangle.
\end{equation}
Here the index $a$ runs over both dimension-six and
dimension-seven four-quark operators, while the
projection onto dimension seven selects their
contributions to the dimension-seven two-quark matrix elements.
The mixing coefficients $K_{aX}$ are obtained directly
from the coefficients of
$\log(\mu_0^2/m_q^2)$ (or $1/\epsilon$) in
\cref{eq:R-renormalized,eq:Rtilde-renormalized,eq:dim6-fourquark-projection,eq:renophysops}.
At the accuracy considered, integration gives
\begin{equation}\label{eq:scaleevoops}
\left.
\langle\mathcal Q_a^{4q}(\mu_0)\rangle^{\mathrm{ren}}
\right|_{\rm dim7}
=
\left.
\langle\mathcal Q_a^{4q}(m_b)\rangle^{\mathrm{ren}}
\right|_{\rm dim7}
+
\log\frac{\mu_0^2}{m_b^2}
\sum_X K_{aX}\langle O_X^{(7)}\rangle.
\end{equation}
The matched two-quark coefficients evolve oppositely,
\begin{equation}\label{eq:scaleevocoeffs}
c_X^{(7)}(\mu_0)
=
c_X^{(7)}(m_b)
-
\log\frac{\mu_0^2}{m_b^2}
\sum_a c_a^{4q}K_{aX}.
\end{equation}
Consequently, the explicit $\mu_0$ dependence cancels
between the two-quark and four-quark contributions
in the complete width, to the order considered.
These relations include only the mixing contributions
determined here; additional QCD evolution lies beyond
the present accuracy.
The choice $\mu_0=\mu_1=m_b$ may subsequently be
adopted for numerical evaluation.
\\
Combining the two-quark contributions with the
dimension-six and dimension-seven four-quark mixing
contributions, we obtain the finite, IR-regulator-independent
coefficients at order $1/m_b^4$.
\\
However, the cancellation of the IR divergences
does not eliminate the dependence of the finite two-quark
matching coefficients on the renormalisation scheme used
to define the $\Delta B=0$ four-quark operators.
This issue was previously discussed for
the Darwin contribution in Ref.~\cite{Mannel:2020fts}.
As we will show in the next section, the two calculations we performed differ in finite terms, free of logarithms, since both calculations use different schemes.
Nevertheless, the complete matching relation in
\cref{eq:dim7-matching}, and hence the physical decay width,
must be independent of the renormalisation scheme.
A change of the renormalisation scheme shifts the renormalised matrix elements of 
the four-quark operators by finite terms proportional to the matrix elements of the two-quark operators,
that is, by terms proportional to the non-perturbative HQE parameters.
Consequently, the scheme adopted for the renormalisation
of the four-quark operators, including the finite parts
of their one-loop contributions, must also be used
when determining the corresponding hadronic matrix elements
entering the total decay width.\footnote{
The hadronic matrix elements may be determined in a
different renormalisation scheme, provided they are
converted consistently to the scheme used for the
matching coefficients before evaluating the total width.}
\\
The scheme difference between our two calculations reflects a slightly different definition of these renormalised matrix elements of $\Delta B = 0$ four-quark operators, and thus two different calculation schemes can only differ by linear combinations of the LO physical $\Delta B = 0$ matching coefficients, with purely numerical prefactors.
Schematically, the matching condition for the total decay rate is given by \cref{eq:dim7-matching}.
While the two-quark matrix elements $\langle O_X^{(i)}\rangle$ are scheme independent, it is possible for the renormalised four-quark matrix elements to differ in two different schemes $A$ and $B$, schematically,
\begin{equation}\label{eq:matrixelementfiniteshift}
    \langle \mathcal{Q}_a^{4q} (\mu_0) \rangle^B = \langle \mathcal{Q}_a^{4q} (\mu_0) \rangle^A - \sum_X \beta_{a,X} \langle{O_X}\rangle \,,
\end{equation}
with rational numbers $\beta_{a,X}$.
The total decay rate is only independent of $\beta_{a,X}$ if the Wilson coefficients of the two-quark operators change in the opposite direction,
\begin{equation}
    c_X^B (\mu_0) = c_X^A (\mu_0) + \sum_a c_a^{4q} \beta_{a,X} \,.
\end{equation}
We will show the explicit scheme conversion between our two schemes, i.e.\ the values of the constants $\beta_{a,X}$, in the next section and generalise the result to an arbitrary scheme.

\section{Analytical Results}
\label{sec:results}
The renormalised finite dimension-seven two-quark contributions to the
inclusive nonleptonic decay width for
$b\to q_1\bar q_2q_3$ at $\mathcal O(1/m_b^4)$
can be written as
\begin{equation}
\Gamma_{1/m_b^4}^{(q_1\bar q_2q_3)}(B)
=\frac{\widetilde{\Gamma}_0}{m_b^4}
\left[
N_c C_1^2(\mu_1) W_{11}^{(q_1\bar q_2q_3)}(\mu_0)
+C_1(\mu_1)C_2(\mu_1)
W_{12}^{(q_1\bar q_2q_3)}(\mu_0)
+N_c C_2^2(\mu_1) W_{22}^{(q_1\bar q_2q_3)}(\mu_0)
\right],
\label{eq:gamma7_general}
\end{equation}
where
\begin{equation}\label{eq:gamma0prefactor}
\widetilde{\Gamma}_0
=\frac{G_F^2m_b^5}{192\pi^3}
|V_{q_1b}V_{q_2q_3}^*|^2.
\end{equation}
Here $N_c=3$ denotes the number of colours and
$\rho=m_c^2/m_b^2$.
The coefficient functions
$W_{ij}^{(q_1\bar q_2q_3)}(\mu_0)$
are linear combinations of the seven independent
dimension-seven two-quark matrix elements defined in
\cref{eq:dim7MatrixElements,eq:color-decomp}.
Their explicit expressions for the different
partonic channels are given below.
We stress that the short-distance matching coefficients
are universal for all $b$ hadrons, although the results
are expressed in terms of the $B$-meson matrix elements
defined in \cref{sec:operator-basis}. Their application to bottom baryons
requires the corresponding hadronic matrix elements.
\subsection{Four-dimensional calculation}\label{subsec:results4D}
We list here the coefficients obtained in the 4-dimensional scheme with light-quark masses as the regulator.
The results obtained in dimensional regularisation
are presented in \cref{sec:resultsdimreg}.
In \cref{subsec:schemeconversion} we show how the results in the two different schemes are related.

\subsubsection{The $b\to c\bar u d$ transition}
\label{sec:results_cud}
For $b\to c\bar u d$ the coefficient functions in \cref{eq:gamma7_general} read
\begin{align}
W_{11}^{(c\bar u d)}&={}\Big[\tfrac{4}{9}(1-\rho)(16-5\rho+4\rho^2-3\rho^3)+\tfrac{16}{3}\log\rho\Big]r_G^4-\tfrac{2}{3}(1+5\rho)(1-\rho)^3 s_B^4
\nonumber\\
&-\Big[\tfrac{8}{9}(1-\rho)(2+2\rho+11\rho^2-9\rho^3)+\tfrac{16}{3}\log\rho\Big]r_E^4\nonumber\\
&
+\Big[\tfrac{2}{9}(1-\rho)(25-11\rho-11\rho^2+9\rho^3)+\tfrac{8}{3}\log\rho\Big]s_E^4
\nonumber\\
&-\Big[\tfrac{1}{36}(1-\rho)(25-23\rho+13\rho^2-3\rho^3)+\tfrac{1}{3}\log\rho\Big]s_{qB}^4
\nonumber\\
&+\Big[\tfrac{2}{9N_c}(1-\rho)(7+\rho+25\rho^2)-\tfrac{8}{3N_c}\rho^3\log\rho
-\tfrac{16}{3N_c}(1-\rho)(1+\rho+\rho^2)\log(1-\rho)\Big]\big(4r_E^{(1)}-r_G^{(1)}\big)
\nonumber\\
&-\tfrac{16}{3N_c}(1-\rho)(1+\rho+\rho^2) r_E^{(1)}
\nonumber\\
&+\Big[\tfrac{8}{3N_c}(1-\rho)(1+\rho+\rho^2) \big(4r_E^{(1)}-r_G^{(1)}\big)\Big]\log\Big(\frac{\mu_0^2}{m_b^2}\Big),
\label{eq:W11_cud}
\end{align}

\begin{flalign}
W_{12}^{(c\bar u d)}
&=\tfrac49\Big[(1-\rho)\big(25+16\rho+19\rho^2-6\rho^3
-12(1+10\rho+\rho^2)\log(1-\rho)\big)
+6(4-9\rho^2-\rho^3)\log\rho\Big]r_G^4
&&\nonumber\\
&-\tfrac{16}{9}\Big[(1-\rho)(4-8\rho+49\rho^2-9\rho^3)
+6(1-4\rho^3)\log\rho
-48(1-\rho^3)\log(1-\rho)\Big]r_E^4
&&\nonumber\\
&-\tfrac43\Big[(1-\rho)(94+69\rho-54\rho^2+5\rho^3-12(5+2\rho-\rho^2)\log(1-\rho))
-6(3-\rho)\rho^2\log\rho\Big]s_B^4
&&\nonumber\\
&+\Big[\tfrac49(1-\rho)(173+149\rho-115\rho^2+9\rho^3)
+\tfrac{16}{3}(1-6\rho^2+2\rho^3)\log\rho
&&\nonumber\\
&\quad-\tfrac{64}{3}(1-\rho)(2+2\rho-\rho^2)\log(1-\rho)\Big]s_E^4
&&\nonumber\\
&+\Big[\tfrac1{18}(1-\rho)(349+223\rho-107\rho^2+3\rho^3)
-\tfrac23(1+3\rho^2-\rho^3)\log\rho
&&\nonumber\\
&\quad-\tfrac43(1-\rho)(11+2\rho-\rho^2)\log(1-\rho)\Big]s_{qB}^4
&&\nonumber\\
&+\Big[\tfrac83(1-\rho)(1+10\rho+\rho^2)r_G^4
-\tfrac{128}{3}(1-\rho)(1+\rho+\rho^2)r_E^4
&&\nonumber\\
&\quad-8(1-\rho)(5+2\rho-\rho^2)
\big(s_B^4-\tfrac14s_{qB}^4\big)
&&\nonumber\\
&\quad+\tfrac{32}{3}(1-\rho)(2+2\rho-\rho^2)
\big(s_E^4-\tfrac18s_{qB}^4\big)\Big]
\log\Big(\frac{\mu_0^2}{m_b^2}\Big).
&&\label{eq:W12_cud}
\end{flalign}

\begin{flalign}
W_{22}^{(c\bar u d)}
&=\tfrac29\Big[(1-\rho)\big(8-\rho+47\rho^2-6\rho^3
-12(4+\rho+\rho^2)\log(1-\rho)\big)
-6\rho^3\log\rho\Big]r_G^4
&&\nonumber\\
&+\tfrac89\Big[(1-\rho)\big(4+16\rho-59\rho^2+9\rho^3
+12(1+\rho+4\rho^2)\log(1-\rho)\big)
-6(3-4\rho)\rho^2\log\rho\Big]r_E^4
&&\nonumber\\
&-\tfrac23\Big[(1-\rho)\big(17+22\rho-32\rho^2+5\rho^3
-12\rho(1-\rho)\log(1-\rho)\big)
-6(2-\rho)\rho^2\log\rho\Big]s_B^4
&&\nonumber\\
&+\tfrac29\Big[(1-\rho)\big(37+49\rho-71\rho^2+9\rho^3
-24(1+2\rho)(1-\rho)\log(1-\rho)\big)
-12(3-2\rho)\rho^2\log\rho\Big]s_E^4
&&\nonumber\\
&+\tfrac1{36}\Big[(1-\rho)\big(47+65\rho-67\rho^2+3\rho^3
+24(1-\rho)^2\log(1-\rho)\big)
-12(3-\rho)\rho^2\log\rho\Big]s_{qB}^4
&&\nonumber\\
&+\tfrac{2}{9N_c}\Big[(1-\rho)(13+4\rho-5\rho^2)
+3(1-3\rho^2)\log\rho
-18(1-\rho^2)\log(1-\rho)\Big](4r_E^{(1)}-r_G^{(1)})
&&\nonumber\\
&-\tfrac8{N_c}(1-\rho)r_E^{(1)}
&&\nonumber\\
&+\tfrac43\Big[(1-\rho)\big((4+\rho+\rho^2)r_G^4
-4(1+\rho+4\rho^2)r_E^4\big)
&&\nonumber\\
&\quad-3\rho(1-\rho)^2\big(s_B^4-\tfrac14s_{qB}^4\big)
+2(1+2\rho)(1-\rho)^2\big(s_E^4-\tfrac18s_{qB}^4\big)
&&\nonumber\\
&\quad+\tfrac{3}{2N_c}(1-\rho^2)(4r_E^{(1)}-r_G^{(1)})\Big]
\log\Big(\frac{\mu_0^2}{m_b^2}\Big).
&&\label{eq:W22_cud}
\end{flalign}
Note that the matrix elements $r_{G}^{(1)}$ and $r_{E}^{(1)}$ do not contribute to the interference term $C_1C_2$ 
at $\mathcal{O}(1/m_b^4)$. The corresponding semi-leptonic result can be obtained from the channel $b\to c\bar u d$ by taking the limit 
$N_c \to 1$, $C_1 \to 1$, $C_2 \to 0$, and setting $r_E^{(1)} = r_G^{(1)} = 0$, together with the appropriate adjustment of CKM factors. In particular, only the contribution from $W_{11}^{(c\bar u d)}$ without the colour-singlet matrix elements survives. 

\subsubsection{The $b\to c\bar c s$ transition}
\label{sec:results_ccs}
For $b\to c\bar c s$, both charm quarks are massive.
We introduce
\begin{equation}
\xi_1=\sqrt{1-4\rho},
\qquad
\xi_2=\log\!\left(\frac{1-\xi_1}{1+\xi_1}\right).
\end{equation}
The coefficient functions read

\begin{flalign}
W_{11}^{(c\bar c s)}
&=\tfrac29\Big[\xi_1(32-5\rho+54\rho^2+72\rho^3)
+6(4-3\rho-14\rho^3-24\rho^4)\xi_2\Big]r_G^4
&&\nonumber\\
&-\tfrac{16}{9}\Big[\xi_1(1-4\rho+39\rho^2+54\rho^3)
+3(1+6\rho^2-20\rho^3-36\rho^4)\xi_2\Big]r_E^4
&&\nonumber\\
&-\tfrac23\Big[\xi_1(1+15\rho-28\rho^2-60\rho^3)
+6\rho(1-4\rho+6\rho^2+20\rho^3)\xi_2\Big]s_B^4
&&\nonumber\\
&+\tfrac29\Big[\xi_1(25+26\rho-114\rho^2-108\rho^3)
+12(1-6\rho^2+16\rho^3+18\rho^4)\xi_2\Big]s_E^4
&&\nonumber\\
&-\tfrac1{36}\Big[\xi_1(25-52\rho+18\rho^2+36\rho^3)
+12(1-3\rho+6\rho^2-2\rho^3-6\rho^4)\xi_2\Big]s_{qB}^4
&&\nonumber\\
&+\tfrac{2}{9N_c\xi_1}\Big[16-71\rho+16\rho^2-24\rho^3
+3\xi_1(1-12\rho^2-4\rho^3)\xi_2
&&\nonumber\\
&\quad+6(1-2\rho+4\rho^2)\log\Big(\frac{\rho}{\xi_1^2}\Big)\Big]
(4r_E^{(1)}-r_G^{(1)})
-\tfrac{8}{3N_c\xi_1}(2-7\rho+2\rho^2)r_E^{(1)}
&&\nonumber\\
&+\tfrac{2}{3N_c\xi_1}(1-2\rho+4\rho^2)
(4r_E^{(1)}-r_G^{(1)})
\log\Big(\frac{\mu_0^2}{m_b^2}\Big).
&&\label{eq:W11_ccs}
\end{flalign}

\begin{flalign}
W_{12}^{(c\bar c s)}
&=\tfrac{4}{9\xi_1}\Big[
7+46\rho-176\rho^2-552\rho^3-288\rho^4
&&\nonumber\\
&\quad-6\xi_1(7-6\rho+18\rho^2+48\rho^3+24\rho^4)\xi_2
+24(2-7\rho+2\rho^2)\log\Big(\frac{\rho}{\xi_1^2}\Big)\Big]r_G^4
&&\nonumber\\
&-\tfrac{16}{9\xi_1}\Big[
22-89\rho+184\rho^2-900\rho^3-432\rho^4
&&\nonumber\\
&\quad+12\xi_1(1-3\rho^2-39\rho^3-18\rho^4)\xi_2
+12(1-2\rho+4\rho^2)\log\Big(\frac{\rho}{\xi_1^2}\Big)\Big]r_E^4
&&\nonumber\\
&-\tfrac{8}{3\xi_1}\Big[
44-152\rho-131\rho^2+182\rho^3+120\rho^4
&&\nonumber\\
&\quad+3\xi_1(5-2\rho-2\rho^2+32\rho^3+20\rho^4)\xi_2
+12\xi_1^2\rho\log\Big(\frac{\rho}{\xi_1^2}\Big)\Big]s_B^4
&&\nonumber\\
&+\tfrac{4}{9\xi_1}\Big[
137-418\rho-754\rho^2+1116\rho^3+432\rho^4
&&\nonumber\\
&\quad+24\xi_1(1-3\rho^2+24\rho^3+9\rho^4)\xi_2
+24\xi_1^2(1+2\rho)\log\Big(\frac{\rho}{\xi_1^2}\Big)\Big]s_E^4
&&\nonumber\\
&+\tfrac{1}{18\xi_1}\Big[
349-1250\rho-590\rho^2+564\rho^3+144\rho^4
&&\nonumber\\
&\quad+12\xi_1(13-6\rho+24\rho^3+6\rho^4)\xi_2
-24\xi_1^4\log\Big(\frac{\rho}{\xi_1^2}\Big)\Big]s_{qB}^4
&&\nonumber\\
&+\tfrac{16}{3\xi_1}\Big[
(2-7\rho+2\rho^2)r_G^4
-2(1-2\rho+4\rho^2)r_E^4
&&\nonumber\\
&\quad-3\xi_1^2\rho\big(s_B^4-\tfrac14s_{qB}^4\big)
+\xi_1^2(1+2\rho)\big(s_E^4-\tfrac18s_{qB}^4\big)
\Big]\log\Big(\frac{\mu_0^2}{m_b^2}\Big).
&&\label{eq:W12_ccs}
\end{flalign}
\begin{flalign}
W_{22}^{(c\bar c s)}
&=\tfrac{4}{9\xi_1}\Big[4-17\rho-2\rho^2-12\rho^3-144\rho^4
+12\big((2-7\rho+2\rho^2)\log\tfrac{\rho}{\xi_1^2}
-\xi_1(2-3\rho+\rho^3+6\rho^4)\xi_2\big)\Big]r_G^4
&&\nonumber\\
&+\tfrac{16}{9\xi_1}\Big[
2+8\rho-61\rho^2+78\rho^3+216\rho^4
+6\xi_1(1+3\rho^2+8\rho^3+18\rho^4)\xi_2
&&\nonumber\\
&\quad-6(1-2\rho+4\rho^2)\log\Big(\frac{\rho}{\xi_1^2}\Big)\Big]r_E^4
&&\nonumber\\
&-\tfrac{2}{3\xi_1}\Big[
(1+2\rho)(17-58\rho-46\rho^2+120\rho^3)
-24\xi_1\rho(1-\rho-\rho^2-5\rho^3)\xi_2
+24\xi_1^2\rho\log\Big(\frac{\rho}{\xi_1^2}\Big)\Big]s_B^4
&&\nonumber\\
&+\tfrac{2}{9\xi_1}\Big[
37-50\rho-386\rho^2+156\rho^3+432\rho^4
-24\xi_1(1-3\rho^2-4\rho^3-9\rho^4)\xi_2
&&\nonumber\\
&\quad+24\xi_1^2(1+2\rho)\log\Big(\frac{\rho}{\xi_1^2}\Big)\Big]s_E^4
&&\nonumber\\
&+\tfrac{1}{36\xi_1}\Big[
47-58\rho-406\rho^2+84\rho^3+144\rho^4
+24\xi_1(1-6\rho+3\rho^2+2\rho^3+3\rho^4)\xi_2
&&\nonumber\\
&\quad-24\xi_1^4\log\Big(\frac{\rho}{\xi_1^2}\Big)\Big]s_{qB}^4
+\tfrac{4}{9N_c}\Big[
\xi_1(11+\rho+6\rho^2)+6(1-2\rho^3)\xi_2
\Big](4r_E^{(1)}-r_G^{(1)})
-\tfrac8{N_c}\xi_1r_E^{(1)}
&&\nonumber\\
&+\tfrac{8}{3\xi_1}\Big[
(2-7\rho+2\rho^2)r_G^4
-2(1-2\rho+4\rho^2)r_E^4
&&\nonumber\\
&\quad-3\xi_1^2\rho\big(s_B^4-\tfrac14s_{qB}^4\big)
+\xi_1^2(1+2\rho)\big(s_E^4-\tfrac18s_{qB}^4\big)
\Big]\log\Big(\frac{\mu_0^2}{m_b^2}\Big).
&&\label{eq:W22_ccs}
\end{flalign}

\subsubsection{The $b\to u\bar c s$ transition}
\label{sec:results_ucs}
For $b\to u\bar c s$, the coefficient functions read

\begin{flalign}
W_{11}^{(u\bar c s)}
&=\tfrac29\Big[(1-\rho)\big(8-\rho+47\rho^2-6\rho^3-12(4+\rho+\rho^2)\log(1-\rho)\big)
-6\rho^3\log\rho\Big]r_G^4
&&\nonumber\\
&+\tfrac89\Big[(1-\rho)\big(4+16\rho-59\rho^2+9\rho^3+12(1+\rho+4\rho^2)\log(1-\rho)\big)
-6(3-4\rho)\rho^2\log\rho\Big]r_E^4
&&\nonumber\\
&-\tfrac23\Big[(1-\rho)\big(17+22\rho-32\rho^2+5\rho^3-12\rho(1-\rho)\log(1-\rho)\big)
-6(2-\rho)\rho^2\log\rho\Big]s_B^4
&&\nonumber\\
&+\tfrac29\Big[(1-\rho)\big(37+49\rho-71\rho^2+9\rho^3-24(1+2\rho)(1-\rho)\log(1-\rho)\big)
-12(3-2\rho)\rho^2\log\rho\Big]s_E^4
&&\nonumber\\
&+\tfrac1{36}\Big[(1-\rho)\big(47+65\rho-67\rho^2+3\rho^3+24(1-\rho)^2\log(1-\rho)\big)
-12(3-\rho)\rho^2\log\rho\Big]s_{qB}^4
&&\nonumber\\
&+\tfrac{2(1-\rho)}{9N_c}\Big[-(16-17\rho+34\rho^2)r_G^{(1)}
+8(5-7\rho+14\rho^2)r_E^{(1)}\Big]
&&\nonumber\\
&-\tfrac{2}{3N_c}\Big[(3+3\rho^2-4\rho^3)\log\rho
-2(1-\rho)(1+\rho+4\rho^2)\log(1-\rho)\Big]
(r_G^{(1)}-4r_E^{(1)})
&&\nonumber\\
&+\tfrac43\Big[(1-\rho)\big((4+\rho+\rho^2)r_G^4
-4(1+\rho+4\rho^2)r_E^4\big)
&&\nonumber\\
&\quad-3\rho(1-\rho)^2s_B^4
+2(1+2\rho)(1-\rho)^2s_E^4
-\tfrac14(1-\rho)^3s_{qB}^4
&&\nonumber\\
&\quad-\tfrac{1}{2N_c}(1-\rho)(1+\rho+4\rho^2)
(r_G^{(1)}-4r_E^{(1)})\Big]
\log\Big(\frac{\mu_0^2}{m_b^2}\Big).
&&\label{eq:W11_ucs}
\end{flalign}

\begin{flalign}
W_{12}^{(u\bar c s)}
&=-\tfrac49\Big[(1-\rho)\big(17+2\rho-121\rho^2+6\rho^3
+24(4+\rho+\rho^2)\log(1-\rho)\big)
+6(3+15\rho+2\rho^3)\log\rho\Big]r_G^4
&&\nonumber\\
&-\tfrac{16}{9}\Big[(1-\rho)\big(16-17\rho+142\rho^2-9\rho^3
-24(1+\rho+4\rho^2)\log(1-\rho)\big)
-6(8\rho^3-6\rho^2-3)\log\rho\Big]r_E^4
&&\nonumber\\
&-\tfrac43\Big[(1-\rho)\big((8-\rho)(13+4\rho-5\rho^2)
-24\rho(1-\rho)\log(1-\rho)\big)
+6(5+5\rho-4\rho^2+2\rho^3)\log\rho\Big]s_B^4
&&\nonumber\\
&+\tfrac49\Big[(1-\rho)\big(149+29\rho-103\rho^2+9\rho^3
-48(1+2\rho)(1-\rho)\log(1-\rho)\big)
&&\nonumber\\
&\quad+12(3-6\rho^2+4\rho^3)\log\rho\Big]s_E^4
&&\nonumber\\
&+\tfrac1{18}\Big[(1-\rho)\big(421+103\rho-107\rho^2+3\rho^3
+48(1-\rho)^2\log(1-\rho)\big)
&&\nonumber\\
&\quad+12(12+15\rho-6\rho^2+2\rho^3)\log\rho\Big]s_{qB}^4
&&\nonumber\\
&+\tfrac{16}{3}\Big[(1-\rho)\big((4+\rho+\rho^2)r_G^4
-4(1+\rho+4\rho^2)r_E^4\big)
&&\nonumber\\
&\quad-3\rho(1-\rho)^2s_B^4
+2(1+2\rho)(1-\rho)^2s_E^4
-\tfrac14(1-\rho)^3s_{qB}^4\Big]
\log\Big(\frac{\mu_0^2}{m_b^2}\Big).
&&\label{eq:W12_ucs}
\end{flalign}

The remaining coefficient is
\begin{equation}
W_{22}^{(u\bar c s)}=W_{11}^{(u\bar c s)}.
\label{eq:W22_ucs}
\end{equation}

\subsubsection{The $b\to u\bar u d$ transition}
\label{sec:results_uud}

For $b\to u\bar u d$, all final-state quarks are
massless, and the coefficient functions are independent
of $\rho$. We find

\begin{flalign}
W_{11}^{(u\bar u d)}=W_{22}^{(u\bar u d)}
&=\tfrac{16}{9}r_G^4+\tfrac{32}{9}r_E^4-\tfrac{34}{3}s_B^4
+\tfrac{74}{9}s_E^4+\tfrac{47}{36}s_{qB}^4
-\tfrac{2}{9N_c}(7r_G^{(1)}-4r_E^{(1)})
&&\nonumber\\
&+\tfrac83\Big[
2(r_G^4-r_E^4)+s_E^4-\tfrac18s_{qB}^4
-\tfrac1{N_c}(r_G^{(1)}-4r_E^{(1)})
\Big]\log\Big(\frac{\mu_0^2}{m_b^2}\Big).
&&\label{eq:W11_uud}
\end{flalign}
\begin{flalign}
W_{12}^{(u\bar u d)}
&=\tfrac49r_G^4+\tfrac{32}{9}r_E^4-\tfrac{440}{3}s_B^4
+\tfrac{740}{9}s_E^4+\tfrac{421}{18}s_{qB}^4
+\tfrac{20}{3}\Big[
2r_G^4-8r_E^4-6s_B^4+4s_E^4+s_{qB}^4
\Big]\log\Big(\frac{\mu_0^2}{m_b^2}\Big).
&&\label{eq:W12_uud}
\end{flalign}
The results for the corresponding CKM-related channels
are obtained by replacing $d\leftrightarrow s$ in the
final state and adjusting the CKM factors accordingly,
neglecting light-quark mass effects.
\\
The four-dimensional results presented here supersede
the preliminary expressions for the $b\to c\bar u d$
and $b\to c\bar c s$ transitions given in~\cite{Mohamed:2026yin}.
The differences arise from revised trace formulas
for the dimension-seven matrix elements and updated
definitions of the $\Delta B=0$ four-quark operators
entering the matching procedure.

\noindent\textbf{Note added:}
During the completion of this work, an independent
calculation of the dimension-seven two-quark coefficients
appeared in Ref.~\cite{Liu:2026qcz}.
We have verified complete agreement between our
four-dimensional results and those of~\cite{Liu:2026qcz},
after accounting for differences in operator bases
and conventions.

\subsection{Scheme conversion}\label{subsec:schemeconversion}
In order to relate the two calculation schemes, we write the \textit{renormalised} four-quark matrix elements as
\begin{equation}\label{eq:schemechange4Ddimreg}
    \langle\mathcal{Q}_a^{4q} (\mu_0) \rangle^{4\mathrm{D}} = \langle\mathcal{Q}_a^{4q} (\mu_0) \rangle^{\mathrm{DR}} - \frac{1}{192\pi^2} \left[ \beta_{a,\tilde{\rho}_D^3} \tilde{\rho}_D^3 + \frac{1}{m_b} \sum_k \beta_{a,p_k} p_k \right] \,,
\end{equation}
with $p_k = r_G^4, r_E^4, s_B^4, s_E^4, s_{qB}^4, r_G^{(1)}, r_E^{(1)}$.
The constants $\beta_{a,X}$ are shown in \cref{tab:schemeconstantsDR24D} for the basis of operators in \cref{sec:dimregdim7basis}.\footnote{It is also possible to express the constants in the basis of Refs.~\cite{Gabbiani:2003pq,Gabbiani:2004tp}, since they multiply only four-dimensional LO coefficients.}
They depend on the Dirac structure of the $\Delta B = 0$ operators, the prescription for the Dirac traces as well as the dimension in which the trace formulas \cite{Mannel:2023yqf} are interpreted and on how $\mathcal{O}(\epsilon)$ terms of the $\Delta B = 0$ coefficients are included.
They can be computed once these ingredients are fixed in both schemes.
For the two schemes considered here, we determined them from the difference of our results in the $b \to c \bar{u} d$ channel, which is already an over-constrained system of equations, since it must hold at every $\rho$ and for all three colour structures.
Since these constants are independent of the decay channels, the agreement in all other channels after the scheme conversion is a cross check.
\begin{table}[t]
\centering
\renewcommand{\arraystretch}{1.35}
\begin{tabular}{lcccccccc}
\toprule
$\beta_{a,X}$ & $\tilde\rho_D^3$ & $r_G^4$ & $r_E^4$ & $s_B^4$ & $s_E^4$ & $s_{qB}^4$ & $r_G^{(1)}$ & $r_E^{(1)}$\\
\midrule
$O_1$ & $48$ & $24$ & $0$ & $24$ & $0$ & $-6$ & $0$ & $0$\\
$O_2$ & $-8$ & $-4$ & $0$ & $\frac{524}{15}$ & $-\frac{48}{5}$ & $-\frac{29}{15}$ & $0$ & $0$\\
$P_1$ & $0$ & $-\frac23$ & $\frac{32}3$ & $-18$ & $\frac{20}3$ & $\frac53$ & $0$ & $0$\\
$P_2$ & $0$ & $-\frac53$ & $\frac83$ & $-3$ & $-\frac23$ & $-\frac16$ & $0$ & $0$\\
\midrule
$O_3$ & \multicolumn{6}{c}{$-\frac1{2N_c}\times O_1$} & $0$ & $0$\\
$O_4$ & \multicolumn{6}{c}{$-\frac1{2N_c}\times O_2$} & $0$ & $0$\\
$P_3$ & \multicolumn{6}{c}{$-\frac1{2N_c}\times P_1$} & $\frac16$ & $-\frac83$\\
$P_4$ & \multicolumn{6}{c}{$-\frac1{2N_c}\times P_2$} & $\frac5{12}$ & $-\frac23$\\
\midrule
$Q_c,\ \bar Q_c$ & $0$ & $0$ & $0$ & $0$ & $0$ & $0$ & $0$ & $0$\\
\bottomrule
\end{tabular}
\caption{Scheme conversion constants between the 4-dimensional mass-regulated and $D$-dimensional dimensionally regularised calculations.}\label{tab:schemeconstantsDR24D}
\end{table}

In order to compare two generic schemes $A$ and $B$ one needs to compute the constants $\beta_{a,X}$ such that
\begin{equation}\label{eq:schemechangegeneral}
    \langle\mathcal{Q}_a^{4q} (\mu_0) \rangle^{B} = \langle\mathcal{Q}_a^{4q} (\mu_0) \rangle^{A} - \frac{1}{192\pi^2} \left[ \beta_{a,\tilde{\rho}_D^3} \tilde{\rho}_D^3 + \frac{1}{m_b} \sum_k \beta_{a,p_k} p_k \right] \,.
\end{equation}
Next, for a specific decay channel $b \to q_1 \bar{q}_2 q_3$ we write the shift as
\begin{equation}\label{eq:schemeshiftrel1}
    N_c C_1^2 \Delta W_{11}^{(q_1\bar{q}_2q_3)} + C_1 C_2 \Delta W_{12}^{(q_1\bar{q}_2q_3)} + N_c C_2^2 \Delta W_{22}^{(q_1\bar{q}_2q_3)} = \sum_q \sum_a T_{a,q} c_{a,\mathcal{T}} (\rho) \beta_a \,, \qquad \beta_a = \sum_X \beta_{a,X} \, p_X \,.
\end{equation}
Here, $q$ runs over all spectator quarks of the four-fermion operators that have the same CKM structure as $b \to q_1 \bar{q}_2 q_3$, $a$ denotes the sum over all $12$ physical $\Delta B = 0$ four-fermion operators, the short-distance coefficients $c_{a,\mathcal{T}}$ and colour factors $T_{a,q}$ are defined in \cref{eq:defineDB0SDcoeffs} and we have introduced the label $X$ to denote the set $\{m_b \, \tilde{\rho}_D^3,r_G^4, r_E^4, s_B^4, s_E^4, s_{qB}^4, r_G^{(1)}, r_E^{(1)}\}$ for brevity.
The term proportional to $m_b \, \tilde{\rho}_D^3$ yields a shift of the dimension-six Darwin coefficient, which we do not include in $W_{ij}$.
For each decay topology $\mathcal{T}$, only two combinations of short-distance functions are needed to express a general scheme shift.
We define
\begin{align}
    J_\mathcal{T} (\rho) &= \sum_\sigma c_{\sigma,\mathcal{T}}\,  \bsig \,, \\
    K_\mathcal{T} (\rho) &= \sum_\sigma c_{\sigma,\mathcal{T}}\,  \bsige \,,
\end{align}
where the sum over $\sigma$ contains only the 6 singlet operators and $\sigma^{(8)}$ denotes the octet operator corresponding to the singlet operator $\mathcal{Q}_\sigma^{4q}$.
With these definitions, the right-hand side of \cref{eq:schemeshiftrel1} becomes
\begin{equation}\label{eq:schemeshiftrel2}
    \sum_\sigma \left[ T_{\mathrm{singlet},q} c_{\sigma,\mathcal{T}} \bsig + 2N_c T_{\mathrm{octet},q} c_{\sigma,\mathcal{T}} \bsige \right] = T_{\mathrm{singlet,q}}\, J_{\mathcal{T}} (\rho) + 2 N_c T_{\mathrm{octet},q} \, K_\mathcal{T} (\rho) \,.
\end{equation}
As an example, we discuss the decay $b \to c \bar{u} d$.
Contributions to this decay arise from the PI ($q=u$) and WA ($q=d$) topologies.
For $q=u$, one finds a total shift of
\begin{equation}
    (C_1^2 + C_2^2) (\JPI + 2N_c \KPI) + 2N_c C_1 C_2 \JPI \,,
\end{equation}
while $q=d$ contributes
\begin{equation}
    C_1^2 (\JWA + 2N_c \KWA) + 2N_c C_1 C_2 \JWA + N_c^2 C_2^2 \JWA \,.
\end{equation}
Adding these contributions, we can read off that
\begin{align}\label{eq:shiftcudgen}
    \Delta W_{11}^{(c\bar{u}d)} &= \frac{1}{N_c}(\JPI + \JWA) + 2(\KPI + \KWA) \,, \qquad \Delta W_{12}^{(c\bar{u}d)} = 2N_c (\JPI + \JWA) \,, \notag \\
    \Delta W_{22}^{(c\bar{u}d)} &= \frac{1}{N_c} \JPI + 2 \KPI + N_c \JWA \,.
\end{align}
Similarly, for the other decay channels, one obtains
\begin{align}
    \Delta W_{11}^{(c\bar{c}s)} &= \frac{1}{N_c} \JWAt + 2 \KWAt \,, \qquad \Delta W_{12}^{(c\bar{c}s)} = 2N_c \JWAt \,, \qquad \Delta W_{22}^{(c\bar{c}s)} = N_c \JWAt \,, \label{eq:shiftccsgen}\\
    \Delta W_{11}^{(u\bar{c}s)} &= \Delta W_{22}^{(u\bar{c}s)} = \left(N_c + \frac{1}{N_c}\right) \JWA + 2\KWA \,, \qquad \Delta W_{12}^{(u\bar{c}s)} = 4 N_c \JWA \,,\label{eq:shiftucsgen} \\
    \Delta W_{11}^{(u\bar{u}d)} &= \Delta W_{22}^{(u\bar{u}d)} = \frac{1}{N_c} (\JPI + \JWA) + N_c \JWA + 2 (\KPI + \KWA) \,, \notag \\
    \Delta W_{12}^{(u\bar{u}d)} &= 2 N_c (\JPI + 2 \JWA) \label{eq:shiftuudgen}\,.
\end{align}
These relations hold for two arbitrary schemes $A$ and $B$ and depend on the schemes only through $\beta_{a,X}$.
For the special case $A = \mathrm{DR}$ and $B = \mathrm{4D}$ the constants of \cref{tab:schemeconstantsDR24D} provide the scheme change between our two calculations.
\\
A future determination of the four-quark operator matrix elements beyond the vacuum-insertion approximation will define a certain scheme.
It is then necessary to convert both the two-quark coefficients and the four-quark matrix elements into the same scheme using a general scheme change.
The relations in \cref{eq:schemeshiftrel1,eq:shiftcudgen,eq:shiftccsgen,eq:shiftucsgen,eq:shiftuudgen} provide these conversions.
\\
Until the four-quark matrix elements are determined in
a well-defined renormalisation scheme, their consistent
combination with the two-quark coefficients remains
uncertain. We therefore propose to use the variation
of the two-quark contribution between different
schemes as an estimate of the
associated theoretical uncertainty.
To illustrate the numerical size of this variation,
we consider the dimension-seven two-quark coefficients,
i.e.\ the expressions in brackets in
\cref{eq:gamma7_general}, multiplied by the corresponding
CKM factors and summed over all decay channels.
As numerical input we use $m_b = \SI{4.8}{\giga\eV}$, $m_c = \SI{1.3}{\giga\eV}$, CKM parameters from the Particle Data Group \cite{ParticleDataGroup:2026mpi} and the LO Wilson coefficients $C_{1,2} (m_b)$ from Ref.~\cite{Mason:2026hko}.
The result depends only on the non-perturbative HQE parameters.
We find
\begin{align}
    \text{4D}: \qquad & 0.111 \, r_E^4 - 0.023 \,r_E^{(1)} - 0.079 \, r_G^4 - 0.000 \, r_G^{(1)} + 0.054 \, s_B^4 - 0.052 \, s_E^4 - 0.007 \, s_{qB}^4 \,, \\
    \text{DR}: \qquad & 0.127 \, r_E^4 - 0.004 \,r_E^{(1)} - 0.074 \, r_G^4 - 0.001 \, r_G^{(1)} + 0.041 \, s_B^4 - 0.044 \, s_E^4 - 0.007 \, s_{qB}^4 \,.
\end{align}
The residual scheme variation between our two schemes after summing the different CKM channels is roughly $32\,\%$ for $s_B^4$.
The factor of $6$ difference in the two coefficients of $r_E^{(1)}$ has little numerical impact since both are rather small.

\section{Summary and Outlook}
\label{sec:outlook}
In this work, we have determined the complete leading-order dimension-seven two-quark contributions to inclusive nonleptonic $b$-hadron decay widths within the heavy quark expansion, 
corresponding to corrections of order $1/m_b^4$.
We have considered all SM current--current transitions, $b\to c\bar u d$, $b\to c\bar c s$, $b\to u\bar c s$ and $b\to u\bar u d$,
including their CKM-related channels and retaining the full charm-quark mass dependence. 
The resulting short-distance coefficients are universal for all hadrons containing a $b$ quark.
\\
We have performed the calculation using the background-field
method in FS gauge, employing two independent approaches to
regularise infrared divergences: finite light-quark masses
in four dimensions and dimensional regularisation.
The infrared singularities are removed through matching
with dimension-seven four-quark operators, including the
relevant subleading contributions from dimension-six operators.
While the four-dimensional calculation employs the known
$\Delta B=0$ four-quark Wilson coefficients of
Refs.~\cite{Gabbiani:2003pq,Gabbiani:2004tp}, we have independently
recomputed these coefficients through dimension seven in
$D=4-2\epsilon$ dimensions, retaining the
$\mathcal{O}(\epsilon)$ terms and evanescent-operator
contributions required for the finite matching.
This two-fold calculation also allows us to investigate the
renormalisation-scheme dependence of the dimension-seven
two-quark coefficients.
As consistency checks, we reproduce the known semileptonic
results and find complete agreement between our final
four-dimensional coefficients and the independent calculation
of Ref.~\cite{Liu:2026qcz}, after accounting for differences
in operator conventions.
\\
An important feature of the nonleptonic corrections is their sensitivity to the colour structure of the dimension-seven operators.
In contrast to semileptonic decays, which depend only on particular combinations of colour-singlet and colour-octet matrix elements, 
nonleptonic decays probe the separate colour-singlet contributions $r_G^{(1)}$ and $r_E^{(1)}$.
Consequently, the dimension-seven two-quark contributions involve seven independent hadronic parameters, rather than the five combinations appearing in semileptonic decays. 
This distinction introduces additional nonperturbative information that cannot be determined from semileptonic observables alone.
\\
Our results complete the tree-level two-quark contributions
at order $1/m_b^4$. Significant progress has also been made
in the spectator sector, where the dimension-seven
short-distance coefficients have recently been determined
at NLO in QCD, including penguin-like contributions
\cite{Liu:2026qcz}. Nevertheless, a precise
phenomenological assessment of the complete dimension-seven
corrections remains limited by the knowledge of the
corresponding nonperturbative matrix elements. In particular,
the additional colour-singlet two-quark matrix elements
identified in this work cannot be constrained by existing
semileptonic fits, while the dimension-seven spectator matrix
elements are still commonly estimated using the vacuum
insertion approximation or phenomenological models.
\\
An important next step is therefore the determination of
these hadronic matrix elements, for example through HQET
sum rules or lattice-QCD calculations. Combining such
determinations with the available short-distance coefficients,
in a consistent renormalisation scheme, would allow a more
reliable assessment of the convergence of the HQE at
order $1/m_b^4$ and its impact on inclusive decay widths
and lifetime ratios of $b$ hadrons. Further improvements
would require perturbative QCD corrections to the
dimension-six and dimension-seven two-quark coefficients.

\section*{Acknowledgments}
We thank Thomas Mannel for valuable discussions and his
assistance in deriving the new trace formulas for the
dimension-seven matrix elements, and Alexey Pivovarov
for helpful discussions.
This work was funded by the Deutsche Forschungsgemeinschaft (DFG, German Research
Foundation) under Germany’s Excellence Strategy – EXC 3107 – Project-ID 533766364 and under grant 396021762-TRR 257. 

\appendix
\section{Expansion of the quark propagator}
\label{app:qpropagator}
As discussed in \cref{subsec:explicit-calculation}, we perform the calculation
using the background-field method in FS
gauge. In this appendix, we derive the quark propagator
expansions required at dimension seven.
\\
We expand the quark propagator in the background gluon
field using FS gauge,
$x^\mu A_\mu(x)=0$, in which
\begin{equation}
A_\mu(x)=
\frac12 x^\rho G_{\rho\mu}(0)
+\frac13 x^\rho x^\sigma D_\sigma G_{\rho\mu}(0)
+\frac18 x^\rho x^\sigma x^\eta
D_\sigma D_\eta G_{\rho\mu}(0)+\cdots.
\label{eq:A_mu}
\end{equation}
Here the strong coupling is absorbed into the background
field, $A_\mu=g_s A_\mu^a t^a$.
All field strengths and their covariant derivatives
are evaluated at the origin.
The two orientations of the propagator are written as
\begin{align}
S(x,0)&=\int\frac{d^4p}{(2\pi)^4}e^{-ip\cdot x}
\left[\mathcal S_0(p)+\mathcal S_1(p)
+\mathcal S_2(p)+\cdots\right] \,,
\label{eq:full-propagator-forward}\\
S(0,x)&=\int\frac{d^4p}{(2\pi)^4}e^{ip\cdot x}
\left[\mathcal S_0(p)+\widetilde{\mathcal S}_1(p)
+\widetilde{\mathcal S}_2(p)+\cdots\right] \,.
\label{eq:full-propagator-reversed}
\end{align}
The subscripts denote the number of field-strength
insertions. The free contribution is given by
\begin{equation}
\mathcal S_0(p)=\frac{\slashed p+m}{p^2-m^2} \,.
\label{eq:S0p}
\end{equation}
\\ 
The contribution linear in the background field,
retaining terms with up to two covariant derivatives
acting on the field strength, is
\begin{align}
\mathcal S_1(p)={}&
\frac{i}{2}G_{\rho\mu}
\frac{(\slashed p+m)\gamma^\mu}{(p^2-m^2)^2}
\left[
\gamma^\rho-
\frac{2p^\rho(\slashed p+m)}{p^2-m^2}
\right]
\nonumber\\
&-\frac23(D_\sigma G_{\rho\mu})
\frac{(\slashed p+m)\gamma^\mu}{(p^2-m^2)^3}
\left[
\gamma^\sigma p^\rho+\gamma^\rho p^\sigma
+g^{\rho\sigma}(\slashed p+m)
-\frac{4p^\rho p^\sigma(\slashed p+m)}{p^2-m^2}
\right]
\nonumber\\
&-\frac{i}{8}(D_\sigma D_\eta G_{\rho\mu})
\frac{(\slashed p+m)\gamma^\mu}{(p^2-m^2)^3}
\Bigg\{
-2\left(
\gamma^\sigma g^{\eta\rho}
+\gamma^\rho g^{\eta\sigma}
+\gamma^\eta g^{\rho\sigma}
\right)
\nonumber\\
&\qquad
+\frac8{p^2-m^2}\left(
\gamma^\sigma p^\eta p^\rho
+\gamma^\rho p^\eta p^\sigma
+\gamma^\eta p^\rho p^\sigma
\right)
\nonumber\\
&\qquad
+\frac{8(\slashed p+m)}{p^2-m^2}
\left(
p^\eta g^{\rho\sigma}
+p^\rho g^{\eta\sigma}
+p^\sigma g^{\eta\rho}
\right)
-\frac{48p^\rho p^\sigma p^\eta(\slashed p+m)}
{(p^2-m^2)^2}
\Bigg\} \,.
\label{eq:S1-prop-dim7}
\end{align}
For the reversed orientation, we obtain
\begin{align}
\widetilde{\mathcal S}_1(p)={}&
-\frac{i}{2}G_{\rho\mu}
\left[
\gamma^\rho-
\frac{2p^\rho(\slashed p+m)}{p^2-m^2}
\right]
\frac{\gamma^\mu(\slashed p+m)}{(p^2-m^2)^2}
\nonumber\\
&-\frac23(D_\sigma G_{\rho\mu})
\left[
\gamma^\sigma p^\rho+\gamma^\rho p^\sigma
+g^{\rho\sigma}(\slashed p+m)
-\frac{4p^\rho p^\sigma(\slashed p+m)}{p^2-m^2}
\right]
\frac{\gamma^\mu(\slashed p+m)}{(p^2-m^2)^3}
\nonumber\\
&-\frac{i}{8}(D_\sigma D_\eta G_{\rho\mu})
\Bigg\{
2\left(
\gamma^\sigma g^{\eta\rho}
+\gamma^\rho g^{\eta\sigma}
+\gamma^\eta g^{\rho\sigma}
\right)
\nonumber\\
&\qquad
-\frac8{p^2-m^2}\left(
\gamma^\sigma p^\eta p^\rho
+\gamma^\rho p^\eta p^\sigma
+\gamma^\eta p^\rho p^\sigma
\right)
\nonumber\\
&\qquad
-\frac{8(\slashed p+m)}{p^2-m^2}
\left(
p^\eta g^{\rho\sigma}
+p^\rho g^{\eta\sigma}
+p^\sigma g^{\eta\rho}
\right)
+\frac{48p^\rho p^\sigma p^\eta(\slashed p+m)}
{(p^2-m^2)^2}
\Bigg\}
\frac{\gamma^\mu(\slashed p+m)}{(p^2-m^2)^3} \,.
\label{eq:S1Tilde-prop-dim7}
\end{align}
\\
The contributions quadratic in the background field
are given by
\begin{align}
\mathcal S_2(p)={}&
-\frac14 G_{\mu\rho}G_{\nu\sigma}
\frac{(\slashed p+m)\gamma^\mu}{(p^2-m^2)^3}
\Bigg\{
\gamma^\rho\gamma^\nu\gamma^\sigma
-\frac{2p^\sigma}{p^2-m^2}
\left[
\gamma^\rho\gamma^\nu(\slashed p+m)
+(\slashed p+m)\gamma^\nu\gamma^\rho
\right]
\nonumber\\
&\qquad
-\frac{4p^\rho}{p^2-m^2}
(\slashed p+m)\gamma^\nu\gamma^\sigma
-\frac{2g^{\rho\sigma}}{p^2-m^2}
(\slashed p+m)\gamma^\nu(\slashed p+m)
\nonumber\\
&\qquad
+\frac{12p^\rho p^\sigma}{(p^2-m^2)^2}
(\slashed p+m)\gamma^\nu(\slashed p+m)
\Bigg\},
\label{eq:S2-prop-dim7}\\[3pt]
\widetilde{\mathcal S}_2(p)={}&
-\frac14 G_{\mu\rho}G_{\nu\sigma}
\Bigg\{
\gamma^\rho\gamma^\mu\gamma^\sigma
-\frac{4p^\sigma}{p^2-m^2}
\gamma^\rho\gamma^\mu(\slashed p+m)
\nonumber\\
&\qquad
-\frac{2p^\rho}{p^2-m^2}
\left[
(\slashed p+m)\gamma^\mu\gamma^\sigma
+\gamma^\sigma\gamma^\mu(\slashed p+m)
\right]
\nonumber\\
&\qquad
-\frac{2g^{\rho\sigma}}{p^2-m^2}
(\slashed p+m)\gamma^\mu(\slashed p+m)
+\frac{12p^\rho p^\sigma}{(p^2-m^2)^2}
(\slashed p+m)\gamma^\mu(\slashed p+m)
\Bigg\}
\frac{\gamma^\nu(\slashed p+m)}{(p^2-m^2)^3} \,.
\label{eq:S20x-prop-dim7}
\end{align}
The above expressions contain all background-field
terms required for the dimension-seven calculation.
\\
The propagator expansions derived here agree with
several results in the literature.
For the forward orientation, the expressions in
\cref{eq:S1-prop-dim7,eq:S2-prop-dim7}
reproduce the massive background-field expansion of~\cite{Grozin:1994hd}.
The terms proportional to $G$ and $DG$ also agree
with the forward and reversed propagators in~\cite{Lenz:2020oce}.
At linear order in the background field, the $D^2G$
contributions agree with the local expansion of the
massive coordinate-space propagator in~\cite{Rusov:2017chr}, while the forward $G^2$
contributions agree with~\cite{Chen:2011qu}.
In the massless limit, comparison with~\cite{Novikov:1984ecy} requires the additional
non-Abelian commutator term identified in~\cite{Grozin:1994hd}.
The reversed $D^2G$ and $G^2$ contributions
are derived independently, taking into account
the ordering of the background-field insertions.

\section{Trace formulas for colour-decomposed matrix elements}
\label{app:trace-formulas}
The trace formulas provide the systematic translation between general hadronic matrix elements 
and the independent HQE parameters~\cite{Mannel:2010wj,Mannel:1994kv,Dassinger:2006md}. 
While the complete set of trace formulas at $\mathcal{O}(1/m_b^4)$ for the combined 
matrix elements $r_G^4$ and $r_E^4$ in \cref{eq:dim7MatrixElements} was derived in~\cite{Mannel:2023yqf,Mannel:2010wj}, 
the colour decomposition of these matrix elements requires corresponding 
formulas for the separate colour-singlet and colour-octet components $r_G^{(1)}$, $r_G^{(8)}$, 
$r_E^{(1)}$, and $r_E^{(8)}$ presented in \cref{eq:color-decomp}. In this appendix, we derive these relations.
\\We start with the colour singlet case and write the most general matrix element
\begin{equation}
\langle B(v)|\bar{b}_{v,j}b_{v,i}\left(G^{a}_{\mu\nu}G^{a}_{\alpha\beta}\right)|B(v)\rangle=\mathcal{M}_{ij,\mu\nu\alpha\beta} \,,
\label{eq:gen-mat-singlet}
\end{equation}
where $i,j$ are Dirac indices and $\mu,\nu,\alpha,\beta$ are Lorentz indices. 
Note that no colour indices appear, since everything is colour singlet. 
Concerning the Lorentz indices, they are constructed from the metric tensor $g$ 
and the velocity vector $v$, and possibly also from Lorentz indices related to the Dirac matrices.
\\For the trivial case of Dirac matrices, we have the four indices generated by the two structures
\begin{align}
R^{(G)}_{\mu\nu\alpha\beta}&=g^{\perp}_{\mu\alpha}g^{\perp}_{\nu\beta}-g^{\perp}_{\nu\alpha}g^{\perp}_{\mu\beta} \,,
\label{eq:R-G-structure} \\
R^{(E)}_{\mu\nu\alpha\beta}&=g^{\perp}_{\mu\alpha}v_{\nu}v_{\beta}-g^{\perp}_{\nu\alpha}v_{\mu}v_{\beta}
-g^{\perp}_{\mu\beta}v_{\alpha}v_{\nu}+g^{\perp}_{\nu\beta}v_{\alpha}v_{\mu} \,,
\label{eq:R-E-structure}
\end{align}
with $g^{\perp}_{\mu\nu}=g_{\mu\nu}-v_{\mu}v_{\nu}$, which are antisymmetric under 
$\mu\leftrightarrow\nu$ and $\alpha\leftrightarrow\beta$ and symmetric under 
$(\mu\nu)\leftrightarrow(\alpha\beta)$. Dirac matrices that carry Lorentz indices are $\gamma_{\mu}$ and $\sigma_{\mu\nu}$. 
Since we are at highest order, $\gamma_{\mu}$ is equivalent to $v_{\mu}$, while 
$\sigma_{\mu\nu}$ is antisymmetric in $\mu$ and $\nu$ and no scalar operator can be 
formed with a single $\sigma_{\mu\nu}$. In this way we obtain
\begin{equation}
\mathcal{M}_{ij,\mu\nu\alpha\beta}=\left(\frac{\not{v}+1}{2}\right)_{ij}
\left[a^{(1)}_{G}R^{(G)}_{\mu\nu\alpha\beta}+a^{(1)}_{E}R^{(E)}_{\mu\nu\alpha\beta}\right] \,,
\label{eq:M-singlet-decomp}
\end{equation}
where $a_{G}^{(1)}$ and $a_{E}^{(1)}$ are determined from Eqs.~\eqref{eq:R-G-structure} 
and \eqref{eq:R-E-structure} in terms of $r_{G}^{(1)}$ and $r_{E}^{(1)}$, and we get
\begin{align}
2M_{B}r_{G}^{(1)} &= 12\left[a^{(1)}_{G}+a^{(1)}_{E}\right] \,,
\label{eq:rG1-relation} \\
2M_{B}r_{E}^{(1)} &= 6\,a^{(1)}_{E}\,.
\label{eq:rE1-relation}
\end{align}
The formulae for the octet part are identical, with the obvious replacement of the
superscript $(1)\to(8)$.

\section{Operators of the \texorpdfstring{$\Delta B = 0$}{Delta B = 0} Hamiltonian in dimensional regularisation}\label{sec:dimregdim7basis}
In our dimensional-regularisation calculation of the $\Delta B = 0$ operator basis, we work with the following operator basis.
For each light-quark flavour $q$ there are $12$ physical operators, expressed in terms of the full-QCD $b$-quark field, $4$ at dimension 6 and $8$ at dimension 7.
\begin{align}\label{eq:dim7DB0basisphysicalDR}
  O_1^q&=(\bar b\gamma^\mu\Mm q)(\bar q\gamma_\mu\Mm b) \,, \notag \\
  O_2^q&=(\bar b\Mm q)(\bar q\Pp b) \,, \notag \\
  O_3^q&=(\bar b\gamma^\mu\Mm t^aq)(\bar q\gamma_\mu\Mm t^ab) \,, \notag \\
  O_4^q&=(\bar b\Mm t^aq)(\bar q\Pp t^ab) \,, \notag \\[4pt]
  P_1^q&=\tfrac1{m_b}(\bar b\gamma^\mu\Mm(iv\!\cdot\! Dq))(\bar q\gamma_\mu\Mm b) \,, \notag \\
  P_2^q&=\tfrac1{m_b}(\bar b\Mm(iv\!\cdot\! Dq))(\bar q\Pp b) \,, \notag \\
  P_3^q&=\tfrac1{m_b}(\bar b\gamma^\mu\Mm t^a(iv\!\cdot\! Dq))(\bar q\gamma_\mu\Mm t^ab) \,, \notag \\
  P_4^q&=\tfrac1{m_b}(\bar b\Mm t^a(iv\!\cdot\! Dq))(\bar q\Pp t^ab) \,, \notag \\[4pt]
  Q_1^{0,q}&=\tfrac1{m_b}(\bar b\Mm(iD_\mu q))(\bar q\gamma^\mu\Mm b) \,, \notag \\
  Q_2^{0,q}&=\tfrac1{m_b}(\bar b\Mm t^a(iD_\mu q))(\bar q\gamma^\mu\Mm t^ab) \,, \notag \\
  \bar Q_1^{0,q}&=\tfrac1{m_b}(\bar b\gamma^\mu\Mm q)\big(-i\qDl{\mu}\Pp b\big) \,, \notag \\
  \bar Q_2^{0,q}&=\tfrac1{m_b}(\bar b\gamma^\mu\Mm t^aq)\big(-i\qDl{\mu}\Pp t^ab\big) \,.
\end{align}
Here, $\bar Q_c^{0,q}=Q_c^{0,q\dagger}$.
In addition, the physical operators need to be supplemented by evanescent operators, defined as
\begin{equation}
\label{eq:evanescent-operators}
\begin{aligned}[b]
  E_1^q&=(\bar b\gamma^\alpha\gamma^\beta\gamma^\rho\Mm q)(\bar q\gamma_\rho\gamma_\beta\gamma_\alpha\Mm b)-(4+a_1\eps)\,O_1\,,\\
  E_2^q&=(\bar b\gamma^\alpha\gamma^\beta\Mm q)(\bar q\gamma_\beta\gamma_\alpha\Pp b) -(4+a_2\eps)\,O_2 \,,\\
  E_3^q&=(\bar b\gamma^\alpha\gamma^\beta\gamma^\rho\Mm t^aq)(\bar q\gamma_\rho\gamma_\beta\gamma_\alpha\Mm t^ab) -(4+a_1\eps)\,O_3\,,\\
  E_4^q&=(\bar b\gamma^\alpha\gamma^\beta\Mm t^aq)(\bar q\gamma_\beta\gamma_\alpha\Pp t^ab) -(4+a_2\eps)\,O_4\\[4pt]
  E^{P,q}_1&=\tfrac1{m_b}(\bar b\gamma^\alpha\gamma^\beta\gamma^\rho\Mm(iv\!\cdot\! Dq))(\bar q\gamma_\rho\gamma_\beta\gamma_\alpha\Mm b) -(4+a'_1\eps)\,P_1\,,\\
  E^{P,q}_2&=\tfrac1{m_b}(\bar b\gamma^\alpha\gamma^\beta\Mm(iv\!\cdot\! Dq))(\bar q\gamma_\beta\gamma_\alpha\Pp b) -(4+a'_2\eps)\,P_2\,,\\
  E^{P,q}_3&=\tfrac1{m_b}(\bar b\gamma^\alpha\gamma^\beta\gamma^\rho\Mm t^a(iv\!\cdot\! Dq))(\bar q\gamma_\rho\gamma_\beta\gamma_\alpha\Mm t^ab) -(4+a'_1\eps)\,P_3\,,\\
  E^{P,q}_4&=\tfrac1{m_b}(\bar b\gamma^\alpha\gamma^\beta\Mm t^a(iv\!\cdot\! Dq))(\bar q\gamma_\beta\gamma_\alpha\Pp t^ab) -(4+a'_2\eps)\,P_4\,,\\[4pt]
  E^{Q,q}_1&=\tfrac1{m_b}(\bar b\gamma^\alpha\Mm(iD_\mu q))(\bar q\gamma^\mu\gamma_\alpha\Pp b)\,,\\
  E^{Q,q}_2&=\tfrac1{m_b}(\bar b\sigma^{\alpha\beta}\Mm(iD_\mu q))(\bar q\gamma^\mu\sigma_{\alpha\beta}\Mm b) +4\,Q_1^{q,0}\,,\\
  E^{Q,q}_3&=\tfrac1{m_b}(\bar b\gamma^\alpha\Mm t^a(iD_\mu q))(\bar q\gamma^\mu\gamma_\alpha\Pp t^ab)\,,\\
  E^{Q,q}_4&=\tfrac1{m_b}(\bar b\sigma^{\alpha\beta}\Mm t^a(iD_\mu q))(\bar q\gamma^\mu\sigma_{\alpha\beta}\Mm t^ab) +4\,Q_2^{q,0}\,,\\[4pt]
  \bar E^{Q,q}_1&=\tfrac1{m_b}(\bar b\gamma^\alpha\Pp\gamma^\mu q)\big(-i\qDl{\mu}\gamma_\alpha\Mm b\big)\,,\\
  \bar E^{Q,q}_2&=\tfrac1{m_b}(\bar b\sigma^{\alpha\beta}\Pp\gamma^\mu q)\big(-i\qDl{\mu}\sigma_{\alpha\beta}\Pp b\big) +4\,\bar Q_1^{q,0} \,,\\
  \bar E^{Q,q}_3&=\tfrac1{m_b}(\bar b\gamma^\alpha\Pp\gamma^\mu t^aq)\big(-i\qDl{\mu}\gamma_\alpha\Mm t^ab\big) \,,\\
  \bar E^{Q,q}_4&=\tfrac1{m_b}(\bar b\sigma^{\alpha\beta}\Pp\gamma^\mu t^aq)\big(-i\qDl{\mu}\sigma_{\alpha\beta}\Pp t^ab\big) +4\,\bar Q_2^{q,0} \,.
\end{aligned}
\end{equation}
The matching coefficients for the physical operators are given by
\begin{equation}\label{eq:defineDB0SDcoeffs}
    c_{a,q}^{4q} = \frac{G_F^2 m_b^2}{\pi} V_{\mathrm{CKM}} \, T_{a , q}\, c_{a,\mathcal{T}} (\rho) \,,
\end{equation}
where $V_{\mathrm{CKM}}$ contains the CKM prefactors of the decay channel, $a$ labels the $12$ physical operators of \cref{eq:dim7DB0basisphysicalDR}, $T_{a,q}$ collects the relevant $\abs{\Delta B} = 1$ coefficients and colour factors relevant for the decay mode, see \cref{tab:matchingcoeffsDB0dim7colour}, and $c_{a,\mathcal{T}} (\rho)$ is the hard loop function for a specific decay topology (Pauli interference (PI), weak annihilation (WA) with one or two massive internal quarks ($\text{WA}_2$)), given in \cref{tab:matchingcoeffsDB0dim7}.
For the colour-octet operators, the hard function is $2 N_c$ times the hard function of the corresponding colour-singlet operator.

\begin{table}[t]
\centering
\renewcommand{\arraystretch}{1.7}
\begin{tabular}{llll}
\toprule
channel & light quark & hard functions & $T_{\mathrm{singlet}}$, \quad $T_{\mathrm{octet}}$\\
\midrule
$b\to c\bar uq'$ & $q=u$ & PI$(\rho)$ & $C_1^2+C_2^2+2N_c C_1C_2$, \quad $C_1^2+C_2^2$\\
 & $q = q^\prime$ & WA$(\rho)$ & $(C_1+N_cC_2)^2$, \quad $C_1^2$\\
$b\to c\bar cq'$ & $q=q'$ & WA$_2(\rho)$ & $(C_1+N_cC_2)^2$, \quad $C_1^2$\\
$b\to u\bar cq'$ & $q=u$ & WA$(\rho)$ & $(N_cC_1+C_2)^2$, \quad $(C_2)^2$\\
 & $q=q^\prime$ & WA$(\rho)$ & $(C_1+N_cC_2)^2$, \quad $(C_1)^2$\\
$b\to u\bar uq'$ & $q=u$ & PI$(0)$ $+$ WA$(0)$ & PI: as for $b\to c\bar uq'$; \quad WA: $(N_cC_1+C_2)^2$, \quad $C_2^2$\\
 & $q=q^\prime$ & WA$(0)$ & $(C_1+N_cC_2)^2$, \quad $C_1^2$\\
\bottomrule
\end{tabular}
\caption{Combinations of colour factors and the $\abs{\Delta B} = 1$ Wilson coefficients entering the matching coefficient of the $\Delta B = 0$ operators. For each decay channel, all of the listed hard functions contribute; the hard function from Pauli interference is labelled PI, the ones from the exchange or annihilation topologies are labelled WA and $\text{WA}_2$, respectively, depending on the number of charm quarks in the loop.}
\label{tab:matchingcoeffsDB0dim7colour}
\end{table}

As an example, we consider the contribution of $q=d$ operators to the decay $b \to c \bar{u} d$, in which case the $\text{WA}(\rho)$ row shows that colour-singlet operators have a prefactor $(C_1+N_c C_2)^2$ and colour-octet operators have a $C_1^2$ prefactor, with $V_{\mathrm{CKM}} = \abs{V_{cb}}^2 \abs{V_{ud}}^2$.
We then have e.g.\ \footnote{We list here only the contributions to $O_2$ and $O_4$ as an example. The contributions to the remaining operators are constructed along the same lines by means of \cref{tab:matchingcoeffsDB0dim7colour} and \cref{tab:matchingcoeffsDB0dim7} for all decay channels.}
\begin{align}
    c_{O_2,d}^{4q} &= \frac{G_F^2 m_b^2}{\pi} \abs{V_{cb}}^2 \abs{V_{ud}}^2 (C_1 + N_c C_2)^2 \frac{(1-\rho)^2 (1+2\rho)}{6 N_c} \,, \notag \\
    c_{O_4,d}^{4q}  &= \frac{G_F^2 m_b^2}{\pi} \abs{V_{cb}}^2 \abs{V_{ud}}^2 C_1^2 \cdot 2N_c \frac{(1-\rho)^2 (1+2\rho)}{6 N_c} \,.
\end{align}

With the appropriate change of basis the finite pieces of our matching coefficients coincide with those of Refs.~\cite{Gabbiani:2003pq,Gabbiani:2004tp}.

\begin{table}[t]
\centering
\renewcommand{\arraystretch}{1.7}
\begin{tabular}{lccc}
\toprule
 & PI$(\rho)$ & WA$(\rho)$ & WA$_2(\rho)$\\
\midrule
$c_{O_1^q}$ & $\frac{(1-\rho)^2}{2N_c}$ & $-\frac{(1-\rho)^2(2+\rho)}{12N_c}$ & $-\frac{(1-\rho)\sqrt{1-4\rho}}{6N_c}$\\
$c_{O_2^q}$ & $0$ & $\frac{(1-\rho)^2(1+2\rho)}{6N_c}$ & $\frac{(1+2\rho)\sqrt{1-4\rho}}{6N_c}$\\
$c_{P_1^q}$ & $\frac{1-\rho^2}{N_c}$ & $\frac{1-\rho^3}{3N_c}$ & $\frac{1-2\rho-2\rho^2}{3N_c\sqrt{1-4\rho}}$\\
$c_{P_2^q}$ & $0$ & $-\frac{2\rho^2(1-\rho)}{N_c}$ & $-\frac{4\rho^2}{N_c\sqrt{1-4\rho}}$\\
$c_{Q_1^{0,q}}$ & $0$ & $-\frac{(1-\rho)^2(1+2\rho)}{6N_c}$ & $-\frac{(1+2\rho)\sqrt{1-4\rho}}{6N_c}$\\
$c_{\bar Q_1^{0,q}}$ & $0$ & $\frac{(1-\rho)^2(1+2\rho)}{6N_c}$ & $\frac{(1+2\rho)\sqrt{1-4\rho}}{6N_c}$\\
\bottomrule
\end{tabular}
\caption{Loop functions of the matching coefficients of the physical $\Delta B = 0$ operators.}
\label{tab:matchingcoeffsDB0dim7}
\end{table}

\section{Dimension-7 two-quark coefficients in dimensional regularisation}\label{sec:resultsdimreg}
In this appendix we list the Wilson coefficients at dimension 7 corresponding to the calculation in dimensional regularisation, the analogue of \cref{subsec:results4D}.
Our normalisation is again as in \cref{eq:gamma7_general,eq:gamma0prefactor}.

For the $b \to c \bar{u} d$ and $b \to c \bar{u} s$ transitions, the Wilson coefficients are given by
\begin{align}
W_{11}^{(c\bar u d),\,\mathrm{DR}}&={}\Big[\tfrac{4}{9}(1-\rho)(16-5\rho+4\rho^{2}-3\rho^{3})+\tfrac{16}{3}\log\rho\Big]r_G^4 -\tfrac{2}{3}(1-\rho)^{3}(1+5\rho)s_B^4
\nonumber\\
&-\Big[\tfrac{8}{9}(1-\rho)(2+2\rho+11\rho^{2}-9\rho^{3})+\tfrac{16}{3}\log\rho\Big]r_E^4
\nonumber\\
&+\Big[\tfrac{2}{9}(1-\rho)(25-11\rho-11\rho^{2}+9\rho^{3})+\tfrac{8}{3}\log\rho\Big]s_E^4
\nonumber\\
&-\Big[\tfrac{1}{36}(1-\rho)(25-23\rho+13\rho^{2}-3\rho^{3})+\tfrac{1}{3}\log\rho\Big]s_{qB}^4
\nonumber\\
&+\Big[\tfrac{2}{3N_c}(1-\rho)(3+\rho+6\rho^{2})-\tfrac{8}{3N_c}\rho^{3}\log\rho
\nonumber\\
&\qquad-\tfrac{16}{3N_c}(1-\rho)(1+\rho+\rho^{2})\log(1-\rho)\Big]\big(4r_E^{(1)}-r_G^{(1)}\big)
\nonumber\\
&+\Big[\tfrac{8}{3N_c}(1-\rho)(1+\rho+\rho^{2})\big(4r_E^{(1)}-r_G^{(1)}\big)\Big]\log\Big(\frac{\mu_0^2}{m_b^2}\Big) \,,
\label{eq:W11_cud_DR}
\end{align}

\begin{align}
W_{12}^{(c\bar u d),\,\mathrm{DR}}&={}-\Big[\tfrac{8}{9}(1-\rho)(2-34\rho+5\rho^{2}+3\rho^{3})
-\tfrac{8}{3}(4-9\rho^{2}-\rho^{3})\log\rho
\nonumber\\
&\qquad+\tfrac{16}{3}(1-\rho)(1+10\rho+\rho^{2})\log(1-\rho)\Big]r_G^4
\nonumber\\
&-\Big[\tfrac{4}{45}(1-\rho)(1181+401\rho-1027\rho^{2}+75\rho^{3})
\nonumber\\
&\qquad-8\rho^{2}(3-\rho)\log\rho-16(1-\rho)(5+2\rho-\rho^{2})\log(1-\rho)\Big]s_B^4
\nonumber\\
&-\Big[\tfrac{16}{9}(1-\rho)(20+8\rho+47\rho^{2}-9\rho^{3})+\tfrac{32}{3}(1-4\rho^{3})\log\rho
\nonumber\\
&\qquad-\tfrac{256}{3}(1-\rho)(1+\rho+\rho^{2})\log(1-\rho)\Big]r_E^4
\nonumber\\
&+\Big[\tfrac{4}{45}(1-\rho)(701+581\rho-727\rho^{2}+45\rho^{3}) +\tfrac{16}{3}(1-6\rho^{2}+2\rho^{3})\log\rho
\nonumber\\
&\qquad-\tfrac{64}{3}(1-\rho)(2+2\rho-\rho^{2})\log(1-\rho)\Big]s_E^4
\nonumber\\
&+\Big[\tfrac{1}{90}(1-\rho)(1763+323\rho-721\rho^{2}+15\rho^{3}) -\tfrac{2}{3}(1+3\rho^{2}-\rho^{3})\log\rho
\nonumber\\
&\qquad-\tfrac{4}{3}(1-\rho)(11+2\rho-\rho^{2})\log(1-\rho)\Big]s_{qB}^4
\nonumber\\
&+\Big[\tfrac{8}{3}(1-\rho)(1+10\rho+\rho^{2})r_G^4 -8(1-\rho)(5+2\rho-\rho^{2})s_B^4 -\tfrac{128}{3}(1-\rho)(1+\rho+\rho^{2})r_E^4
\nonumber\\
&\qquad+\tfrac{32}{3}(1-\rho)(2+2\rho-\rho^{2})s_E^4 +\tfrac{2}{3}(1-\rho)(11+2\rho-\rho^{2})s_{qB}^4\Big]\log\Big(\frac{\mu_0^2}{m_b^2}\Big) \,,
\label{eq:W12_cud_DR} \\
W_{22}^{(c\bar u d),\,\mathrm{DR}}&={}\Big[\tfrac{4}{3}(1-\rho)(5-\rho+3\rho^{2}-\rho^{3})-\tfrac{4}{3}\rho^{3}\log\rho -\tfrac{8}{3}(1-\rho)(4+\rho+\rho^{2})\log(1-\rho)\Big]r_G^4
\nonumber\\
&-\Big[\tfrac{2}{45}(1-\rho)(161+371\rho-697\rho^{2}+75\rho^{3})-4\rho^{2}(2-\rho)\log\rho
\nonumber\\
&\qquad-8\rho(1-\rho)^{2}\log(1-\rho)\Big]s_B^4
\nonumber\\
&+\Big[\tfrac{8}{3}\rho(1-\rho)(4-19\rho+3\rho^{2})-\tfrac{16}{3}\rho^{2}(3-4\rho)\log\rho
\nonumber\\
&\qquad+\tfrac{32}{3}(1-\rho)(1+\rho+4\rho^{2})\log(1-\rho)\Big]r_E^4
\nonumber\\
&+\Big[\tfrac{2}{15}(1-\rho)(57+77\rho-169\rho^{2}+15\rho^{3})-\tfrac{8}{3}\rho^{2}(3-2\rho)\log\rho
\nonumber\\
&\qquad-\tfrac{16}{3}(1-\rho)^{2}(1+2\rho)\log(1-\rho)\Big]s_E^4
\nonumber\\
&+\Big[\tfrac{1}{180}(1-\rho)(13+373\rho-521\rho^{2}+15\rho^{3})-\tfrac{1}{3}\rho^{2}(3-\rho)\log\rho
\nonumber\\
&\qquad+\tfrac{2}{3}(1-\rho)^{3}\log(1-\rho)\Big]s_{qB}^4
\nonumber\\
&+\Big[\tfrac{1}{9N_c}(1-\rho)(29+11\rho-10\rho^{2})+\tfrac{2}{3N_c}(1-3\rho^{2})\log\rho
\nonumber\\
&\qquad-\tfrac{4}{N_c}(1-\rho)(1+\rho)\log(1-\rho)\Big]\big(4r_E^{(1)}-r_G^{(1)}\big)
\nonumber\\
&-\tfrac{4}{N_c}(1-\rho)^{2}r_E^{(1)}
\nonumber\\
&+\Big[\tfrac{4}{3}(1-\rho)(4+\rho+\rho^{2})r_G^4 -4\rho(1-\rho)^{2}s_B^4 -\tfrac{16}{3}(1-\rho)(1+\rho+4\rho^{2})r_E^4
\nonumber\\
&\qquad+\tfrac{8}{3}(1-\rho)^{2}(1+2\rho)s_E^4-\tfrac{1}{3}(1-\rho)^{3}s_{qB}^4 +\tfrac{2}{N_c}(1-\rho)(1+\rho)\big(4r_E^{(1)}-r_G^{(1)}\big)\Big]\log\Big(\frac{\mu_0^2}{m_b^2}\Big) \,.
\label{eq:W22_cud_DR}
\end{align}

For the $b \to c \bar{c} d$ and $b \to c \bar{c} s$ transitions, the Wilson coefficients are given by
\begin{align}
W_{11}^{(c\bar c s),\,\mathrm{DR}}&={}\Big[\tfrac{2}{9}(32-5\rho+54\rho^{2}+72\rho^{3})\xi_1 +\tfrac{4}{3}(4-3\rho-14\rho^{3}-24\rho^{4})\xi_2\Big]r_G^4
\nonumber\\
&-\Big[\tfrac{2}{3}(1+15\rho-28\rho^{2}-60\rho^{3})\xi_1 +4\rho(1-4\rho+6\rho^{2}+20\rho^{3})\xi_2\Big]s_B^4
\nonumber\\
&-\Big[\tfrac{16}{9}(1-4\rho+39\rho^{2}+54\rho^{3})\xi_1 +\tfrac{16}{3}(1+6\rho^{2}-20\rho^{3}-36\rho^{4})\xi_2\Big]r_E^4
\nonumber\\
&+\Big[\tfrac{2}{9}(25+26\rho-114\rho^{2}-108\rho^{3})\xi_1 +\tfrac{8}{3}(1-6\rho^{2}+16\rho^{3}+18\rho^{4})\xi_2\Big]s_E^4
\nonumber\\
&-\Big[\tfrac{1}{36}(25-52\rho+18\rho^{2}+36\rho^{3})\xi_1 +\tfrac{1}{3}(1-3\rho+6\rho^{2}-2\rho^{3}-6\rho^{4})\xi_2\Big]s_{qB}^4
\nonumber\\
&+\Big[\tfrac{1}{3N_c}\frac{11-48\rho-16\rho^{3}}{\xi_1} +\tfrac{4}{3N_c}\frac{1-2\rho+4\rho^{2}}{\xi_1}\log\rho -\tfrac{4}{3N_c}\frac{1-2\rho+4\rho^{2}}{\xi_1}\log(1-4\rho)
\nonumber\\
&\qquad+\tfrac{2}{3N_c}(1-12\rho^{2}-4\rho^{3})\xi_2\Big]\big(4r_E^{(1)}-r_G^{(1)}\big)
\nonumber\\
&-\tfrac{4}{N_c}\xi_1r_E^{(1)}
\nonumber\\
&+\Big[\tfrac{2}{3N_c}\frac{1-2\rho+4\rho^{2}}{\xi_1}\big(4r_E^{(1)}-r_G^{(1)}\big)\Big]\log\Big(\frac{\mu_0^2}{m_b^2}\Big) \,,
\label{eq:W11_ccs_DR}\\
W_{12}^{(c\bar c s),\,\mathrm{DR}}&={}\Big[\tfrac{4}{9}\frac{29-52\rho-160\rho^{2}-552\rho^{3}-288\rho^{4}}{\xi_1} +\tfrac{32}{3}\frac{2-7\rho+2\rho^{2}}{\xi_1}\log\rho
\nonumber\\
&\qquad-\tfrac{32}{3}\frac{2-7\rho+2\rho^{2}}{\xi_1}\log(1-4\rho) -\tfrac{8}{3}(7-6\rho+18\rho^{2}+48\rho^{3}+24\rho^{4})\xi_2\Big]r_G^4
\nonumber\\
&-\Big[\tfrac{8}{45}(613+401\rho-795\rho^{2}-450\rho^{3})\xi_1 +32\rho\xi_1\log\rho-32\rho\xi_1\log(1-4\rho)
\nonumber\\
&\qquad+8(5-2\rho-2\rho^{2}+32\rho^{3}+20\rho^{4})\xi_2\Big]s_B^4
\nonumber\\
&-\Big[\tfrac{16}{9}\frac{26-97\rho+164\rho^{2}-900\rho^{3}-432\rho^{4}}{\xi_1} +\tfrac{64}{3}\frac{1-2\rho+4\rho^{2}}{\xi_1}\log\rho -\tfrac{64}{3}\frac{1-2\rho+4\rho^{2}}{\xi_1}\log(1-4\rho)
\nonumber\\
&\qquad+\tfrac{64}{3}(1-3\rho^{2}-39\rho^{3}-18\rho^{4})\xi_2\Big]r_E^4
\nonumber\\
&+\Big[\tfrac{4}{45}(671+622\rho-1530\rho^{2}-540\rho^{3})\xi_1 +\tfrac{32}{3}(1+2\rho)\xi_1\log\rho -\tfrac{32}{3}(1+2\rho)\xi_1\log(1-4\rho)
\nonumber\\
&\qquad+\tfrac{32}{3}(1-3\rho^{2}+24\rho^{3}+9\rho^{4})\xi_2\Big]s_E^4
\nonumber\\
&+\Big[\tfrac{1}{90}(1523+826\rho-750\rho^{2}-180\rho^{3})\xi_1 -\tfrac{4}{3}\xi_1^{3}\log\rho+\tfrac{4}{3}\xi_1^3\log(1-4\rho)
\nonumber\\
&\qquad+\tfrac{2}{3}(13-6\rho+24\rho^{3}+6\rho^{4})\xi_2\Big]s_{qB}^4
\nonumber\\
&+\Big[\tfrac{16}{3}\frac{2-7\rho+2\rho^{2}}{\xi_1}r_G^4 -16\rho\,\xi_1s_B^4 -\tfrac{32}{3}\frac{1-2\rho+4\rho^{2}}{\xi_1}r_E^4 +\tfrac{16}{3}(1+2\rho)\xi_1s_E^4
\nonumber\\
&\qquad-\tfrac{2}{3}\xi_1^{3}s_{qB}^4\Big]\log\Big(\frac{\mu_0^2}{m_b^2}\Big) \,,
\label{eq:W12_ccs_DR}
\end{align}

\begin{align}
W_{22}^{(c\bar c s),\,\mathrm{DR}}&={}\Big[\tfrac{4}{3}\frac{5-22\rho+2\rho^{2}-4\rho^{3}-48\rho^{4}}{\xi_1} +\tfrac{16}{3}\frac{2-7\rho+2\rho^{2}}{\xi_1}\log\rho -\tfrac{16}{3}\frac{2-7\rho+2\rho^{2}}{\xi_1}\log(1-4\rho)
\nonumber\\
&\qquad-\tfrac{16}{3}(2-3\rho+\rho^{3}+6\rho^{4})\xi_2\Big]r_G^4
\nonumber\\
&-\Big[\tfrac{2}{45}(161+742\rho-330\rho^{2}-900\rho^{3})\xi_1+16\rho\xi_1\log\rho -16\rho\xi_1\log(1-4\rho)
\nonumber\\
&\qquad-16\rho(1-\rho-\rho^{2}-5\rho^{3})\xi_2\Big]s_B^4
\nonumber\\
&+\Big[\tfrac{16}{3}\frac{\rho(4-17\rho+26\rho^{2}+72\rho^{3})}{\xi_1} -\tfrac{32}{3}\frac{1-2\rho+4\rho^{2}}{\xi_1}\log\rho +\tfrac{32}{3}\frac{1-2\rho+4\rho^{2}}{\xi_1}\log(1-4\rho)
\nonumber\\
&\qquad+\tfrac{32}{3}(1+3\rho^{2}+8\rho^{3}+18\rho^{4})\xi_2\Big]r_E^4
\nonumber\\
&+\Big[\tfrac{2}{15}(57+154\rho-110\rho^{2}-180\rho^{3})\xi_1 +\tfrac{16}{3}(1+2\rho)\xi_1\log\rho-\tfrac{16}{3}(1+2\rho)\xi_1\log(1-4\rho)
\nonumber\\
&\qquad-\tfrac{16}{3}(1-3\rho^{2}-4\rho^{3}-9\rho^{4})\xi_2\Big]s_E^4
\nonumber\\
&+\Big[\tfrac{1}{180}(13+746\rho-150\rho^{2}-180\rho^{3})\xi_1 -\tfrac{2}{3}\xi_1^{3}\log\rho+\tfrac{2}{3}\xi_1^{3}\log(1-4\rho)
\nonumber\\
&\qquad+\tfrac{2}{3}(1-6\rho+3\rho^{2}+2\rho^{3}+3\rho^{4})\xi_2\Big]s_{qB}^4
\nonumber\\
&+\Big[\tfrac{4}{9N_c}(11+\rho+6\rho^{2})\xi_1 +\tfrac{8}{3N_c}(1-2\rho^{3})\xi_2\Big]\big(4r_E^{(1)}-r_G^{(1)}\big)
\nonumber\\
&-\tfrac{8}{N_c}\xi_1r_E^{(1)}
\nonumber\\
&+\Big[\tfrac{8}{3}\frac{2-7\rho+2\rho^{2}}{\xi_1}r_G^4 -8\rho\,\xi_1s_B^4 -\tfrac{16}{3}\frac{1-2\rho+4\rho^{2}}{\xi_1}r_E^4 +\tfrac{8}{3}(1+2\rho)\xi_1s_E^4
\nonumber\\
&\qquad-\tfrac{1}{3}\xi_1^3 s_{qB}^4\Big]\log\Big(\frac{\mu_0^2}{m_b^2}\Big) \,.
\label{eq:W22_ccs_DR}
\end{align}

For the $b \to u \bar{c} d$ and $b \to u \bar{c} s$ transitions, the Wilson coefficients are given by
\begin{align}
W_{11}^{(u\bar c s),\,\mathrm{DR}}&={}\Big[\tfrac{4}{3}(1-\rho)(5-\rho+3\rho^{2}-\rho^{3})-\tfrac{4}{3}\rho^{3}\log\rho -\tfrac{8}{3}(1-\rho)(4+\rho+\rho^{2})\log(1-\rho)\Big]r_G^4
\nonumber\\
&-\Big[\tfrac{2}{45}(1-\rho)(161+371\rho-697\rho^{2}+75\rho^{3})-4\rho^{2}(2-\rho)\log\rho
\nonumber\\
&\qquad-8\rho(1-\rho)^{2}\log(1-\rho)\Big]s_B^4
\nonumber\\
&+\Big[\tfrac{8}{3}\rho(1-\rho)(4-19\rho+3\rho^{2})-\tfrac{16}{3}\rho^{2}(3-4\rho)\log\rho +\tfrac{32}{3}(1-\rho)(1+\rho+4\rho^{2})\log(1-\rho)\Big]r_E^4
\nonumber\\
&+\Big[\tfrac{2}{15}(1-\rho)(57+77\rho-169\rho^{2}+15\rho^{3})-\tfrac{8}{3}\rho^{2}(3-2\rho)\log\rho -\tfrac{16}{3}(1-\rho)^{2}(1+2\rho)\log(1-\rho)\Big]s_E^4
\nonumber\\
&+\Big[\tfrac{1}{180}(1-\rho)(13+373\rho-521\rho^{2}+15\rho^{3})-\tfrac{1}{3}\rho^{2}(3-\rho)\log\rho +\tfrac{2}{3}(1-\rho)^{3}\log(1-\rho)\Big]s_{qB}^4
\nonumber\\
&+\Big[\tfrac{1}{3N_c}(1-\rho)(11-11\rho+18\rho^{2})+\tfrac{2}{3N_c}(3+3\rho^{2}-4\rho^{3})\log\rho
\nonumber\\
&\qquad-\tfrac{4}{3N_c}(1-\rho)(1+\rho+4\rho^{2})\log(1-\rho)\Big]\big(4r_E^{(1)}-r_G^{(1)}\big)
\nonumber\\
&-\tfrac{4}{N_c}(1-\rho)^{2}r_E^{(1)}
\nonumber\\
&+\Big[\tfrac{4}{3}(1-\rho)(4+\rho+\rho^{2})r_G^4 -4\rho(1-\rho)^{2}s_B^4 -\tfrac{16}{3}(1-\rho)(1+\rho+4\rho^{2})r_E^4 +\tfrac{8}{3}(1-\rho)^{2}(1+2\rho)s_E^4
\nonumber\\
&\qquad-\tfrac{1}{3}(1-\rho)^{3}s_{qB}^4 +\tfrac{2}{3N_c}(1-\rho)(1+\rho+4\rho^{2})\big(4r_E^{(1)}-r_G^{(1)}\big)\Big]\log\Big(\frac{\mu_0^2}{m_b^2}\Big) \,,
\label{eq:W11_ucs_DR}
\end{align}

\begin{align}
W_{12}^{(u\bar c s),\,\mathrm{DR}}&={}\Big[\tfrac{4}{3}(1-\rho)(9-4\rho+21\rho^{2}-2\rho^{3}) -\tfrac{8}{3}(3+15\rho+2\rho^{3})\log\rho
\nonumber\\
&\qquad-\tfrac{32}{3}(1-\rho)(4+\rho+\rho^{2})\log(1-\rho)\Big]r_G^4
\nonumber\\
&-\Big[\tfrac{4}{45}(1-\rho)(1372+367\rho-1094\rho^{2}+75\rho^{3}) +8(5+5\rho-4\rho^{2}+2\rho^{3})\log\rho
\nonumber\\
&\qquad-32\rho(1-\rho)^{2}\log(1-\rho)\Big]s_B^4
\nonumber\\
&-\Big[\tfrac{16}{3}(1-\rho)(8-3\rho+46\rho^{2}-3\rho^{3})+\tfrac{32}{3}(3+6\rho^{2}-8\rho^{3})\log\rho
\nonumber\\
&\qquad-\tfrac{128}{3}(1-\rho)(1+\rho+4\rho^{2})\log(1-\rho)\Big]r_E^4
\nonumber\\
&+\Big[\tfrac{4}{15}(1-\rho)(239+39\rho-273\rho^{2}+15\rho^{3})+\tfrac{16}{3}(3-6\rho^{2}+4\rho^{3})\log\rho
\nonumber\\
&\qquad-\tfrac{64}{3}(1-\rho)^{2}(1+2\rho)\log(1-\rho)\Big]s_E^4
\nonumber\\
&+\Big[\tfrac{1}{90}(1-\rho)(1661+611\rho-907\rho^{2}+15\rho^{3})
\nonumber\\
&\qquad+\tfrac{2}{3}(12+15\rho-6\rho^{2}+2\rho^{3})\log\rho+\tfrac{8}{3}(1-\rho)^{3}\log(1-\rho)\Big]s_{qB}^4
\nonumber\\
&+\Big[\tfrac{16}{3}(1-\rho)(4+\rho+\rho^{2})r_G^4 -16\rho(1-\rho)^{2}s_B^4 -\tfrac{64}{3}(1-\rho)(1+\rho+4\rho^{2})r_E^4
\nonumber\\
&\qquad+\tfrac{32}{3}(1-\rho)^{2}(1+2\rho)s_E^4 -\tfrac{4}{3}(1-\rho)^{3}s_{qB}^4\Big]\log\Big(\frac{\mu_0^2}{m_b^2}\Big) \,,
\label{eq:W12_ucs_DR} \\
W_{22}^{(u\bar c s),\,\mathrm{DR}}&={}W_{11}^{(u\bar c s), \,\mathrm{DR}} \,.
\label{eq:W22_ucs_DR}
\end{align}

For the $b \to u \bar{u} d$ and $b \to u \bar{u} s$ transitions, the Wilson coefficients are given by
\begin{align}
W_{11}^{(u\bar u d),\,\mathrm{DR}}&={}\tfrac{20}{3}r_G^4 -\tfrac{322}{45}s_B^4 +\tfrac{38}{5}s_E^4 +\tfrac{13}{180}s_{qB}^4 +\tfrac{2}{N_c}\big(4r_E^{(1)}-r_G^{(1)}\big)
\nonumber\\
& \qquad+\Big[\tfrac{16}{3}r_G^4 -\tfrac{16}{3}r_E^4 +\tfrac{8}{3}s_E^4 -\tfrac{1}{3}s_{qB}^4 +\tfrac{8}{3N_c}\big(4r_E^{(1)}-r_G^{(1)}\big)\Big]\log\Big(\frac{\mu_0^2}{m_b^2}\Big) \,,
\label{eq:W11_uud_DR} \\
W_{12}^{(u\bar u d),\,\mathrm{DR}}&={} -\tfrac{8}{3}r_G^4-\tfrac{5308}{45}s_B^4 -32r_E^4+\tfrac{332}{5}s_E^4+\tfrac{1901}{90}s_{qB}^4
\nonumber\\
& \qquad+\Big[\tfrac{40}{3}r_G^4 -40s_B^4 -\tfrac{160}{3}r_E^4 +\tfrac{80}{3}s_E^4 +\tfrac{20}{3}s_{qB}^4\Big]\log\Big(\frac{\mu_0^2}{m_b^2}\Big) \,,
\label{eq:W12_uud_DR} \\
W_{22}^{(u\bar u d),\,\mathrm{DR}}&={} W_{11}^{(u\bar u d),\,\mathrm{DR}}\,.
\label{eq:W22_uud_DR}
\end{align}

\bibliographystyle{JHEP}
\bibliography{citation}

@article{HeavyFlavorAveragingGroupHFLAV:2024ctg,
    author = "Banerjee, Swagato and others",
    collaboration = "Heavy Flavor Averaging Group (HFLAV)",
    title = "{Averages of $b$-hadron, $c$-hadron, and $\tau$-lepton properties as of 2023}",
    eprint = "2411.18639",
    archivePrefix = "arXiv",
    primaryClass = "hep-ex",
    month = "11",
    year = "2024"
}

@article{Albrecht:2024oyn,
    author = "Albrecht, Johannes and Bernlochner, Florian and Lenz, Alexander and Rusov, Aleksey",
    title = "{Lifetimes of b-hadrons and mixing of neutral B-mesons: theoretical and experimental status}",
    eprint = "2402.04224",
    archivePrefix = "arXiv",
    primaryClass = "hep-ph",
    reportNumber = "SI-HEP-2024-04",
    doi = "10.1140/epjs/s11734-024-01124-3",
    journal = "Eur. Phys. J. ST",
    volume = "233",
    number = "2",
    pages = "359--390",
    year = "2024"
}

@article{Finauri:2023kte,
    author = "Finauri, Gael and Gambino, Paolo",
    title = "{The q$^{2}$ moments in inclusive semileptonic B decays}",
    eprint = "2310.20324",
    archivePrefix = "arXiv",
    primaryClass = "hep-ph",
    reportNumber = "TUM-HEP 1477/23",
    doi = "10.1007/JHEP02(2024)206",
    journal = "JHEP",
    volume = "02",
    pages = "206",
    year = "2024"
}

@article{Franco:2002fc,
    author = "Franco, E. and Lubicz, V. and Mescia, F. and Tarantino, C.",
    title = "{Lifetime ratios of beauty hadrons at the next-to-leading order in QCD}",
    eprint = "hep-ph/0203089",
    archivePrefix = "arXiv",
    reportNumber = "RM3-TH-02-3, ROME1-1333-02, SHEP-02-04",
    doi = "10.1016/S0550-3213(02)00262-6",
    journal = "Nucl. Phys. B",
    volume = "633",
    pages = "212--236",
    year = "2002"
}

@article{King:2021jsq,
    author = "King, Daniel and Lenz, Alexander and Rauh, Thomas",
    title = "{SU(3) breaking effects in B and D meson lifetimes}",
    eprint = "2112.03691",
    archivePrefix = "arXiv",
    primaryClass = "hep-ph",
    reportNumber = "IPPP/21/38, SI-HEP-2021-026, SFB-257-P3H-21-071",
    doi = "10.1007/JHEP06(2022)134",
    journal = "JHEP",
    volume = "06",
    pages = "134",
    year = "2022"
}

@article{Kirk:2017juj,
    author = "Kirk, M. and Lenz, A. and Rauh, T.",
    title = "{Dimension-six matrix elements for meson mixing and lifetimes from sum rules}",
    eprint = "1711.02100",
    archivePrefix = "arXiv",
    primaryClass = "hep-ph",
    reportNumber = "IPPP/17/65, IPPP-17-65",
    doi = "10.1007/JHEP12(2017)068",
    journal = "JHEP",
    volume = "12",
    pages = "068",
    year = "2017",
    note = "[Erratum: JHEP 06, 162 (2020)]"
}

@article{Gabbiani:2004tp,
    author = "Gabbiani, Fabrizio and Onishchenko, Andrei I. and Petrov, Alexey A.",
    title = "{Spectator effects and lifetimes of heavy hadrons}",
    eprint = "hep-ph/0407004",
    archivePrefix = "arXiv",
    reportNumber = "WSU-HEP-0404, MCTP-04-36",
    doi = "10.1103/PhysRevD.70.094031",
    journal = "Phys. Rev. D",
    volume = "70",
    pages = "094031",
    year = "2004"
}

@article{Gabbiani:2003pq,
    author = "Gabbiani, Fabrizio and Onishchenko, Andrei I. and Petrov, Alexey A.",
    title = "{Lambda(b) lifetime puzzle in heavy quark expansion}",
    eprint = "hep-ph/0303235",
    archivePrefix = "arXiv",
    reportNumber = "WSU-HEP-0303, MCTP-03-13",
    doi = "10.1103/PhysRevD.68.114006",
    journal = "Phys. Rev. D",
    volume = "68",
    pages = "114006",
    year = "2003"
}

@article{Beneke:2002rj,
    author = "Beneke, Martin and Buchalla, Gerhard and Greub, Christoph and Lenz, Alexander and Nierste, Ulrich",
    title = "{The $B^+ -B^0_d$ Lifetime Difference Beyond Leading Logarithms}",
    eprint = "hep-ph/0202106",
    archivePrefix = "arXiv",
    reportNumber = "PITHA-02-05, CERN-TH-2002-019, BUTP-02-2, FERMILAB-PUB-02-016-T",
    doi = "10.1016/S0550-3213(02)00561-8",
    journal = "Nucl. Phys. B",
    volume = "639",
    pages = "389--407",
    year = "2002"
}

@article{Black:2026qfv,
    author = "Black, Matthew and Harlander, Robert V. and Kohnen, Jonas T. and Lange, Fabian and Rago, Antonio and Shindler, Andrea and Witzel, Oliver",
    title = "{Bag Parameters for Heavy Meson Lifetimes from a Lattice QCD Calculation at the SU(3)F-symmetric Point}",
    eprint = "2603.28516",
    archivePrefix = "arXiv",
    primaryClass = "hep-ph",
    reportNumber = "SI-HEP-2026-07, P3H-26-023, ZU-TH 13/26, TTK-26-06",
    doi = "10.1103/2vg9-34y9",
    journal = "Phys. Rev. Lett.",
    volume = "137",
    number = "19",
    pages = "191905",
    year = "2026"
}

@article{Black:2026dzp,
    author = "Black, Matthew and Harlander, Robert V. and Kohnen, Jonas T. and Lange, Fabian and Rago, Antonio and Shindler, Andrea and Witzel, Oliver",
    title = "{Heavy-meson bag parameters using gradient flow}",
    eprint = "2603.28517",
    archivePrefix = "arXiv",
    primaryClass = "hep-lat",
    reportNumber = "SI-HEP-2026-08, P3H-26-024, ZU-TH 14/26, TTK-26-05",
    doi = "10.1103/47j9-h8s5",
    journal = "Phys. Rev. D",
    volume = "114",
    number = "9",
    pages = "094503",
    year = "2026"
}

@article{Lenz:2026hby,
    author = "Lenz, Alexander and Piscopo, Maria Laura and Rusov, Aleksey V.",
    title = "{Predictions for $b$-baryon lifetimes at NNLO-QCD}",
    eprint = "2607.06538",
    archivePrefix = "arXiv",
    primaryClass = "hep-ph",
    reportNumber = "TUM-HEP-1586/25, P3H-26-022, SI-HEP-2026-06, CERN-TH-2026-142",
    month = "7",
    year = "2026"
}

@article{Liu:2026icp,
    author = "Liu, Chia-Wei",
    title = "{Dimension-seven spectator effects in charm-hadron lifetimes at NLO}",
    eprint = "2611.20747",
    archivePrefix = "arXiv",
    primaryClass = "hep-ph",
    month = "11",
    year = "2026"
}

@phdthesis{Piscopo:2021ogu,
    author = "Piscopo, Maria Laura",
    title = "{Higher order corrections to the lifetime of heavy hadrons}",
    eprint = "2112.03137",
    archivePrefix = "arXiv",
    primaryClass = "hep-ph",
    doi = "10.25819/ubsi/10024",
    school = "Siegen U.",
    year = "2021"
}

@article{Mannel:2018mqv,
    author = "Mannel, Thomas and Vos, K. Keri",
    title = "{Reparametrization Invariance and Partial Re-Summations of the Heavy Quark Expansion}",
    eprint = "1802.09409",
    archivePrefix = "arXiv",
    primaryClass = "hep-ph",
    reportNumber = "SI-HEP-2018-02, QFET-2018-01",
    doi = "10.1007/JHEP06(2018)115",
    journal = "JHEP",
    volume = "06",
    pages = "115",
    year = "2018"
}

@article{Novikov:1984ecy,
    author = "Novikov, V. A. and Shifman, M. A. and Vainshtein, A. I. and Zakharov, V. I.",
    title = "{Calculations in external fields in quantum chromodynamics. Technical review}",
    doi = "10.1002/prop.19840321102",
    journal = "Fortsch. Phys.",
    volume = "32",
    number = "11",
    pages = "585--622",
    year = "1984"
}

@article{Lenz:2014jha,
    author = "Lenz, Alexander",
    editor = "Bigi, Ikaros I and Gambino, Paolo and Mannel, Thomas",
    title = "{Lifetimes and heavy quark expansion}",
    eprint = "1405.3601",
    archivePrefix = "arXiv",
    primaryClass = "hep-ph",
    reportNumber = "IPPP-14-46, DCPT-14-92, IPPP/14/46 DCPT/14/92",
    doi = "10.1142/S0217751X15430058",
    journal = "Int. J. Mod. Phys. A",
    volume = "30",
    number = "10",
    pages = "1543005",
    year = "2015"
}

@article{Egner:2024azu,
    author = {Egner, Manuel and Fael, Matteo and Sch\"onwald, Kay and Steinhauser, Matthias},
    title = "{Nonleptonic B-meson decays to next-to-next-to-leading order}",
    eprint = "2406.19456",
    archivePrefix = "arXiv",
    primaryClass = "hep-ph",
    reportNumber = "CERN-TH-2024-089, P3H-24-041, TTP24-020, ZU-TH 30/24",
    doi = "10.1007/JHEP10(2024)144",
    journal = "JHEP",
    volume = "10",
    pages = "144",
    year = "2024",
    note = "[Erratum: JHEP 02, 147 (2025)]"
}

@article{Egner:2024lay,
    author = {Egner, Manuel and Fael, Matteo and Lenz, Alexander and Piscopo, Maria Laura and Rusov, Aleksey V. and Sch\"onwald, Kay and Steinhauser, Matthias},
    title = "{Total decay rates of B mesons at NNLO-QCD}",
    eprint = "2412.14035",
    archivePrefix = "arXiv",
    primaryClass = "hep-ph",
    reportNumber = "TUM-HEP-1545/24, P3H-24-101, SI-HEP-2024-31, TTP24-046, Nikhef
  2024-019, ZU-TH 67/24",
    doi = "10.1007/JHEP04(2025)106",
    journal = "JHEP",
    volume = "04",
    pages = "106",
    year = "2025"
}

@article{Bigi:1992su,
    author = "Bigi, Ikaros I. Y. and Uraltsev, N. G. and Vainshtein, A. I.",
    title = "{Nonperturbative corrections to inclusive beauty and charm decays: QCD versus phenomenological models}",
    eprint = "hep-ph/9207214",
    archivePrefix = "arXiv",
    reportNumber = "FERMILAB-PUB-92-158-T, UND-HEP-92-BIG04, TPI-MINN-92-30-T",
    doi = "10.1016/0370-2693(92)90908-M",
    journal = "Phys. Lett. B",
    volume = "293",
    pages = "430--436",
    year = "1992",
    note = "[Erratum: Phys.Lett.B 297, 477--477 (1992)]"
}

@article{Mannel:2025fvj,
    author = "Mannel, Thomas and Moreno, Daniel and Pivovarov, Alexei A.",
    title = "{QCD corrections for subleading powers in $1/m_b $for the nonleptonic $ b\to c \bar{c} s$ transition}",
    eprint = "2503.18775",
    archivePrefix = "arXiv",
    primaryClass = "hep-ph",
    doi = "10.1103/PhysRevD.111.094035",
    journal = "Phys. Rev. D",
    volume = "111",
    number = "9",
    pages = "094035",
    year = "2025"
}

@article{Mannel:2024uar,
    author = "Mannel, Thomas and Moreno, Daniel and Pivovarov, Alexei A.",
    title = "{QCD corrections at subleading power for inclusive nonleptonic $b\to c \bar{u} d$ decays}",
    eprint = "2408.06767",
    archivePrefix = "arXiv",
    primaryClass = "hep-ph",
    doi = "10.1103/PhysRevD.110.094011",
    journal = "Phys. Rev. D",
    volume = "110",
    number = "9",
    pages = "094011",
    year = "2024"
}

@article{Mannel:2023zei,
    author = "Mannel, Thomas and Moreno, Daniel and Pivovarov, Alexei A.",
    title = "{Heavy-quark expansion for lifetimes: Toward the QCD corrections to power suppressed terms}",
    eprint = "2304.08964",
    archivePrefix = "arXiv",
    primaryClass = "hep-ph",
    doi = "10.1103/PhysRevD.107.114026",
    journal = "Phys. Rev. D",
    volume = "107",
    number = "11",
    pages = "114026",
    year = "2023"
}

@article{Lenz:2020oce,
    author = "Lenz, Alexander and Piscopo, Maria Laura and Rusov, Aleksey V.",
    title = "{Contribution of the Darwin operator to non-leptonic decays of heavy quarks}",
    eprint = "2004.09527",
    archivePrefix = "arXiv",
    primaryClass = "hep-ph",
    reportNumber = "IPPP/20/12",
    doi = "10.1007/JHEP12(2020)199",
    journal = "JHEP",
    volume = "12",
    pages = "199",
    year = "2020"
}

@article{Moreno:2020rmk,
    author = "Moreno, Daniel",
    title = "{Completing $1/m_b^3$ corrections to non-leptonic bottom-to-up-quark decays}",
    eprint = "2009.08756",
    archivePrefix = "arXiv",
    primaryClass = "hep-ph",
    doi = "10.1007/JHEP01(2021)051",
    journal = "JHEP",
    volume = "01",
    pages = "051",
    year = "2021"
}

@article{Lenz:2022pgw,
    author = {Lenz, Alexander and M\"uller, Jakob and Piscopo, Maria Laura and Rusov, Aleksey V.},
    title = "{Taming new physics in $ b \to c \bar{u} d,s$ 
    with $\tau(B^+)/\tau(B_{d})$ and $ {a}_{sl}^d $}",
    eprint = "2211.02724",
    archivePrefix = "arXiv",
    primaryClass = "hep-ph",
    reportNumber = "SI-HEP-2022-32",
    doi = "10.1007/JHEP09(2023)028",
    journal = "JHEP",
    volume = "09",
    pages = "028",
    year = "2023"
}

@article{Black:2024bus,
    author = {Black, Matthew and Lang, Martin and Lenz, Alexander and W\"uthrich, Zachary},
    title = "{HQET sum rules for matrix elements of dimension-six four-quark operators for meson lifetimes within and beyond the Standard Model}",
    eprint = "2412.13270",
    archivePrefix = "arXiv",
    primaryClass = "hep-ph",
    reportNumber = "P3H-24-098, SI-HEP-2024-29",
    doi = "10.1007/JHEP04(2025)081",
    journal = "JHEP",
    volume = "04",
    pages = "081",
    year = "2025"
}

@article{Dassinger:2006md,
      author         = "Dassinger, Benjamin M. and Mannel, Thomas and Turczyk,
                        Sascha",
      title          = "{Inclusive semi-leptonic B decays to order $1/m_b^4$}",
      journal        = "JHEP",
      volume         = "03",
      year           = "2007",
      pages          = "087",
      doi            = "10.1088/1126-6708/2007/03/087",
      eprint         = "hep-ph/0611168",
      archivePrefix  = "arXiv",
      primaryClass   = "hep-ph",
      reportNumber   = "SI-HEP-2006-15",
      SLACcitation   = "%%CITATION = HEP-PH/0611168;%%"
}

@article{Mannel:2023yqf,
    author = "Mannel, Thomas and Milutin, Ilija S. and Vos, K. Keri",
    title = "{Inclusive semileptonic $ b\to c\ell \overline{\nu} $ decays to order $ 1/{m}_b^5 $}",
    eprint = "2311.12002",
    archivePrefix = "arXiv",
    primaryClass = "hep-ph",
    reportNumber = "SI-HEP-2023-28, P3H-23-092, Nikhef-2023-04",
    doi = "10.1007/JHEP02(2024)226",
    journal = "JHEP",
    volume = "02",
    pages = "226",
    year = "2024",
    note = "[Erratum: JHEP 02, 167 (2025)]"
}

@article{Nogueira:1991ex,
    author = "Nogueira, Paulo",
    title = "{Automatic Feynman Graph Generation}",
    reportNumber = "IFM-7-91",
    doi = "10.1006/jcph.1993.1074",
    journal = "J. Comput. Phys.",
    volume = "105",
    pages = "279--289",
    year = "1993"
}

@article{Gerlach:2022qnc,
    author = "Gerlach, Marvin and Herren, Florian and Lang, Martin",
    title = "{tapir: A tool for topologies, amplitudes, partial fraction decomposition and input for reductions}",
    eprint = "2201.05618",
    archivePrefix = "arXiv",
    primaryClass = "hep-ph",
    reportNumber = "TTP22-005, P3H-22-009, FERMILAB-PUB-22-025-T",
    doi = "10.1016/j.cpc.2022.108544",
    journal = "Comput. Phys. Commun.",
    volume = "282",
    pages = "108544",
    year = "2023"
}

@article{Vermaseren:2000nd,
    author = "Vermaseren, J. A. M.",
    title = "{New features of FORM}",
    eprint = "math-ph/0010025",
    archivePrefix = "arXiv",
    month = "10",
    year = "2000"
}

@article{Ruijl:2017dtg,
    author = "Ruijl, Ben and Ueda, Takahiro and Vermaseren, Jos",
    title = "{FORM version 4.2}",
    eprint = "1707.06453",
    archivePrefix = "arXiv",
    primaryClass = "hep-ph",
    month = "7",
    year = "2017"
}

@article{Klappert:2020nbg,
    author = {Klappert, Jonas and Lange, Fabian and Maierh{\"o}fer, Philipp and Usovitsch, Johann},
    title = "{Integral reduction with Kira 2.0 and finite field methods}",
    eprint = "2008.06494",
    archivePrefix = "arXiv",
    primaryClass = "hep-ph",
    reportNumber = "TTK-20-24, P3H-20-041, FR-PHENO-2020-11, MITP/20-044",
    doi = "10.1016/j.cpc.2021.108024",
    journal = "Comput. Phys. Commun.",
    volume = "266",
    pages = "108024",
    year = "2021"
}

@article{Maierhofer:2017gsa,
    author = {Maierh{\"o}fer, Philipp and Usovitsch, Johann and Uwer, Peter},
    title = "{Kira{\textemdash}A Feynman integral reduction program}",
    eprint = "1705.05610",
    archivePrefix = "arXiv",
    primaryClass = "hep-ph",
    doi = "10.1016/j.cpc.2018.04.012",
    journal = "Comput. Phys. Commun.",
    volume = "230",
    pages = "99--112",
    year = "2018"
}

@article{Mohamed:2025zgx,
    author = "Mohamed, Ali",
    title = "{Are Subleading Effects Really Subleading? $B$-Meson Decays in Mesogenesis}",
    eprint = "2511.04858",
    archivePrefix = "arXiv",
    primaryClass = "hep-ph",
    reportNumber = "P3H-25-089, SI-HEP-2025-24",
    month = "11",
    year = "2025"
}

@article{Huber:2005yg,
    author = "Huber, Tobias and Ma{\^\i}tre, Daniel",
    title = "{HypExp, a Mathematica package for expanding hypergeometric functions around integer-valued parameters}",
    eprint = "hep-ph/0507094",
    archivePrefix = "arXiv",
    reportNumber = "ZU-TH-13-05",
    doi = "10.1016/j.cpc.2006.01.007",
    journal = "Comput. Phys. Commun.",
    volume = "175",
    pages = "122--144",
    year = "2006"
}

@article{Huber:2007dx,
    author = "Huber, Tobias and Ma{\^\i}tre, Daniel",
    title = "{HypExp 2, Expanding hypergeometric functions about half-integer parameters}",
    eprint = "0708.2443",
    archivePrefix = "arXiv",
    primaryClass = "hep-ph",
    reportNumber = "SLAC-PUB-12748, PITHA-07-06",
    doi = "10.1016/j.cpc.2007.12.008",
    journal = "Comput. Phys. Commun.",
    volume = "178",
    pages = "755--776",
    year = "2008"
}

@article{Mertig:1990an,
    author = "Mertig, R. and Böhm, M. and Denner, A.",
    title = "{FEYN CALC: Computer algebraic calculation of Feynman amplitudes}",
    doi = "10.1016/0010-4655(91)90130-D",
    journal = "Comput. Phys. Commun.",
    volume = "64",
    pages = "345--359",
    year = "1991"
}

@article{Shtabovenko:2016sxi,
    author = "Shtabovenko, V. and Mertig, R. and Orellana, F.",
    title = "{New Developments in FeynCalc 9.0}",
    eprint = "1601.01167",
    archivePrefix = "arXiv",
    primaryClass = "hep-ph",
    doi = "10.1016/j.cpc.2016.06.008",
    journal = "Comput. Phys. Commun.",
    volume = "207",
    pages = "432--444",
    year = "2016"
}

@article{Lee:2012cn,
    author = "Lee, Roman N.",
    title = "{LiteRed 1.4: a powerful tool for reduction of multiloop integrals}",
    eprint = "1212.2685",
    archivePrefix = "arXiv",
    primaryClass = "hep-ph",
    reportNumber = "BUDKER-INP-2012-21",
    doi = "10.1088/1742-6596/523/1/012059",
    journal = "J. Phys. Conf. Ser.",
    volume = "523",
    pages = "012059",
    year = "2014"
}

@article{Davies:2026cci,
    author = "Davies, J. and Kaneko, T. and Marinissen, C. and Ueda, T. and Vermaseren, J. A. M.",
    title = "{FORM Version 5.0}",
    eprint = "2601.19982",
    archivePrefix = "arXiv",
    primaryClass = "hep-ph",
    month = "1",
    year = "2026"
}

@article{Mannel:2010wj,
    author = "Mannel, Thomas and Turczyk, Sascha and Uraltsev, Nikolai",
    title = "{Higher Order Power Corrections in Inclusive B Decays}",
    eprint = "1009.4622",
    archivePrefix = "arXiv",
    primaryClass = "hep-ph",
    reportNumber = "SI-HEP-2010-11",
    doi = "10.1007/JHEP11(2010)109",
    journal = "JHEP",
    volume = "11",
    pages = "109",
    year = "2010"
}

@article{Mannel:1994kv,
    author = "Mannel, Thomas",
    title = "{Higher order 1/m corrections at zero recoil}",
    eprint = "hep-ph/9403249",
    archivePrefix = "arXiv",
    reportNumber = "CERN-TH-7162-94",
    doi = "10.1103/PhysRevD.50.428",
    journal = "Phys. Rev. D",
    volume = "50",
    pages = "428--441",
    year = "1994"
}

@article{Mannel:2020fts,
    author = "Mannel, Thomas and Moreno, Daniel and Pivovarov, Alexei",
    title = "{Heavy quark expansion for heavy hadron lifetimes: completing the $ 1/{m}_b^3 $ corrections}",
    eprint = "2004.09485",
    archivePrefix = "arXiv",
    primaryClass = "hep-ph",
    reportNumber = "SI-HEP-2020-09 SFB-257-P3H-20-015",
    doi = "10.1007/JHEP08(2020)089",
    journal = "JHEP",
    volume = "08",
    pages = "089",
    year = "2020"
}

@article{Fael:2018vsp,
    author = "Fael, Matteo and Mannel, Thomas and Keri Vos, K.",
    title = "{$V_{cb}$ determination from inclusive $b \to c$ decays: an alternative method}",
    eprint = "1812.07472",
    archivePrefix = "arXiv",
    primaryClass = "hep-ph",
    reportNumber = "SI-HEP-2018-35, QFET-2018-22",
    doi = "10.1007/JHEP02(2019)177",
    journal = "JHEP",
    volume = "02",
    pages = "177",
    year = "2019"
}

@article{Lang:2025ios,
    author = "Lang, Martin and Lenz, Alexander and Mohamed, Ali and Piscopo, Maria Laura and Rusov, Aleksey V.",
    title = "{$B$-meson decay width up to $1/m_b^3$ corrections within and beyond the Standard Model}",
    eprint = "2512.14635",
    archivePrefix = "arXiv",
    primaryClass = "hep-ph",
    reportNumber = "TUM-HEP-1583/25 P3H-25-110 SI-HEP-2025-29 Nikhef 2025-020",
    month = "12",
    year = "2025"
}

@article{Moretti:2026waq,
    author = "Moretti, Francesco and Nierste, Ulrich and Reeck, Pascal and Steinhauser, Matthias",
    title = "{Next-to-next-to-leading QCD corrections to the $ {\mathrm{B}}^{+}-{\mathrm{B}}_{\mathrm{d}}^0 $, D$^{+}${\,}{\ensuremath{-}}{\,}D$^{0}$, and $ {\mathrm{D}}_{\mathrm{s}}^{+}-{\mathrm{D}}^0 $ lifetime ratios}",
    eprint = "2604.24841",
    archivePrefix = "arXiv",
    primaryClass = "hep-ph",
    reportNumber = "P3H-26-030, TTP26-014",
    doi = "10.1007/JHEP09(2026)250",
    journal = "JHEP",
    volume = "09",
    pages = "250",
    year = "2026"
}

@article{Finauri:2025moments,
    author = "Finauri, Gael",
    title = "{Kinematic Moments of $\bar{B}\to X_c\ell\bar{\nu}_\ell$ to Order $\mathcal{O}(\Lambda_{\rm QCD}^5/m_b^5)$}",
    eprint = "2501.09090",
    archivePrefix = "arXiv",
    primaryClass = "hep-ph",
    doi = "10.1007/JHEP04(2025)112",
    journal = "JHEP",
    volume = "04",
    pages = "112",
    year = "2025"
}

@article{Heinonen:2014hqe,
    author = "Heinonen, Johannes and Mannel, Thomas",
    title = "{Improved Estimates for the Parameters of the Heavy Quark Expansion}",
    eprint = "1407.4384",
    archivePrefix = "arXiv",
    primaryClass = "hep-ph",
    doi = "10.1016/j.nuclphysb.2014.09.017",
    journal = "Nucl. Phys. B",
    volume = "889",
    pages = "46--63",
    year = "2014"
}

@article{Gambino:2016hqe,
    author = "Gambino, Paolo and Healey, Kristopher J. and Turczyk, Sascha",
    title = "{Taming the higher power corrections in semileptonic B decays}",
    eprint = "1606.06174",
    archivePrefix = "arXiv",
    primaryClass = "hep-ph",
    doi = "10.1016/j.physletb.2016.10.023",
    journal = "Phys. Lett. B",
    volume = "763",
    pages = "60--65",
    year = "2016"
}

@article{Fael:2026xaz,
    author = "Fael, Matteo and Milutin, Ilija S. and Prim, Markus and Vos, K. Keri",
    title = "{Inclusive $B$ decays, lifetimes, and $|V_{cb}|$: a unified heavy-quark expansion analysis}",
    eprint = "2609.28752",
    archivePrefix = "arXiv",
    primaryClass = "hep-ph",
    reportNumber = "Nikhef 2026-011",
    month = "9",
    year = "2026"
}

@article{Liu:2026qcz,
    author = "Liu, Chia-Wei",
    title = "{Penguin-like contributions to bottom-hadron lifetimes at NLO at dimension seven}",
    eprint = "2612.13055",
    archivePrefix = "arXiv",
    primaryClass = "hep-ph",
    month = "12",
    year = "2026"
}

@article{Mohamed:2026yin,
    author = "Mohamed, Ali",
    title = "{More than a Lifetime: Towards Precision Predictions for B-Meson Decays in the Standard Model and Beyond}",
    journal = "Ph.D. thesis, Universit{\"a}t Siegen",
    year = "2026",
    note = "[\href{https://arxiv.org/abs/2610.25311}{arXiv:2610.25311}]"
}

@article{Grozin:1994hd,
    author = "Grozin, A. G.",
    title = "{Methods of calculation of higher power corrections in QCD}",
    eprint = "hep-ph/9412238",
    archivePrefix = "arXiv",
    reportNumber = "OUT-4102-54",
    doi = "10.1142/S0217751X95001674",
    journal = "Int. J. Mod. Phys. A",
    volume = "10",
    pages = "3497--3529",
    year = "1995"
}

@article{Rusov:2017chr,
    author = "Rusov, Aleksey V.",
    title = "{Higher-twist effects in light-cone sum rule for the $B\rightarrow \pi $ form factor}",
    eprint = "1705.01929",
    archivePrefix = "arXiv",
    primaryClass = "hep-ph",
    reportNumber = "SI-HEP-2017-07, QFET-2017-06",
    doi = "10.1140/epjc/s10052-017-5000-9",
    journal = "Eur. Phys. J. C",
    volume = "77",
    number = "7",
    pages = "442",
    year = "2017"
}

@article{Chen:2011qu,
    author = "Chen, Wei and Cai, Zi-Xing and Zhu, Shi-Lin",
    title = "{Masses of the tensor mesons with $J^{P}=2^{-}$}",
    eprint = "1107.4949",
    archivePrefix = "arXiv",
    primaryClass = "hep-ph",
    doi = "10.1016/j.nuclphysb.2014.08.006",
    journal = "Nucl. Phys. B",
    volume = "887",
    pages = "201--215",
    year = "2014"
}

@article{ParticleDataGroup:2026mpi,
    author = "Takahashi, F. and others",
    collaboration = "Particle Data Group",
    title = "{Review of Particle Physics}",
    doi = "10.1142/s0217751x26300115",
    journal = "Int. J. Mod. Phys. A",
    volume = "41",
    number = "22",
    pages = "2630011",
    year = "2026"
}

@article{Mason:2026hko,
    author = "Mason, Robert and Moretti, Francesco and Nierste, Ulrich and Steinhauser, Matthias",
    title = "{$|\Delta F| = 1$ current-current weak Hamiltonian at next-to-next-to-next-to-leading accuracy}",
    eprint = "2612.11892",
    archivePrefix = "arXiv",
    primaryClass = "hep-ph",
    reportNumber = "P3H-26-100, TTP26-045",
    month = "12",
    year = "2026"
}

@article{Shifman:1984wx,
    author = "Shifman, Mikhail A. and Voloshin, M. B.",
    title = "{Preasymptotic Effects in Inclusive Weak Decays of Charmed Particles}",
    reportNumber = "ITEP-62-1984",
    journal = "Sov. J. Nucl. Phys.",
    volume = "41",
    pages = "120",
    year = "1985"
}

@article{Chay:1990da,
    author = "Chay, Junegone and Georgi, Howard and Grinstein, Benjamin",
    title = "{Lepton energy distributions in heavy meson decays from QCD}",
    reportNumber = "HUTP-90-A035",
    doi = "10.1016/0370-2693(90)90916-T",
    journal = "Phys. Lett. B",
    volume = "247",
    pages = "399--405",
    year = "1990"
}

@article{Bigi:1993fe,
    author = "Bigi, Ikaros I. Y. and Shifman, Mikhail A. and Uraltsev, N. G. and Vainshtein, Arkady I.",
    editor = "Bigi, Ikaros I and Gambino, Paolo and Mannel, Thomas",
    title = "{QCD predictions for lepton spectra in inclusive heavy flavor decays}",
    eprint = "hep-ph/9304225",
    archivePrefix = "arXiv",
    reportNumber = "UND-HEP-93-BIG01, TPI-MINN-93-12-T, UMN-TH-1149-93",
    doi = "10.1103/PhysRevLett.71.496",
    journal = "Phys. Rev. Lett.",
    volume = "71",
    pages = "496--499",
    year = "1993"
}

@article{Blok:1993va,
    author = "Blok, B. and Koyrakh, L. and Shifman, Mikhail A. and Vainshtein, A. I.",
    title = "{Differential distributions in semileptonic decays of the heavy flavors in QCD}",
    eprint = "hep-ph/9307247",
    archivePrefix = "arXiv",
    reportNumber = "NSF-ITP-93-68, TPI-MINN-93-33-T, UMN-TH-1208-93",
    doi = "10.1103/PhysRevD.50.3572",
    journal = "Phys. Rev. D",
    volume = "49",
    pages = "3356",
    year = "1994",
    note = "[Erratum: Phys.Rev.D 50, 3572 (1994)]"
}

@article{Mannel:1993su,
    author = "Mannel, Thomas",
    title = "{Operator product expansion for inclusive semileptonic decays in heavy quark effective field theory}",
    eprint = "hep-ph/9308262",
    archivePrefix = "arXiv",
    reportNumber = "IKDA-93-26",
    doi = "10.1016/0550-3213(94)90625-4",
    journal = "Nucl. Phys. B",
    volume = "413",
    pages = "396--412",
    year = "1994"
}

@article{Khoze:1983yp,
    author = "Khoze, Valery A. and Shifman, Mikhail A.",
    title = "{HEAVY QUARKS}",
    reportNumber = "DESY-83-105",
    doi = "10.1070/PU1983v026n05ABEH004398",
    journal = "Sov. Phys. Usp.",
    volume = "26",
    pages = "387",
    year = "1983"
}

@article{Khoze:1986fa,
    author = "Khoze, Valery A. and Shifman, Mikhail A. and Uraltsev, N. G. and Voloshin, M. B.",
    title = "{On Inclusive Hadronic Widths of Beautiful Particles}",
    reportNumber = "ITEP-86-156",
    journal = "Sov. J. Nucl. Phys.",
    volume = "46",
    pages = "112",
    year = "1987"
}

@article{Bigi:1991ir,
    author = "Bigi, Ikaros I. Y. and Uraltsev, N. G.",
    title = "{Gluonic enhancements in non-spectator beauty decays: An Inclusive mirage though an exclusive possibility}",
    reportNumber = "UND-HEP-91-BIG06",
    doi = "10.1016/0370-2693(92)90066-D",
    journal = "Phys. Lett. B",
    volume = "280",
    pages = "271--280",
    year = "1992"
}

@article{Manohar:1993qn,
    author = "Manohar, Aneesh V. and Wise, Mark B.",
    title = "{Inclusive semileptonic B and polarized Lambda(b) decays from QCD}",
    eprint = "hep-ph/9308246",
    archivePrefix = "arXiv",
    reportNumber = "UCSD-PTH-93-14, CALT-68-1883",
    doi = "10.1103/PhysRevD.49.1310",
    journal = "Phys. Rev. D",
    volume = "49",
    pages = "1310--1329",
    year = "1994"
}

\end{document}